\documentclass[12pt,a4paper]{article}
\usepackage[top=25truemm,bottom=25truemm,left=22truemm,right=22truemm]{geometry}

\usepackage{graphicx}
\usepackage{siunitx}
\usepackage{array}
\usepackage{amsmath}
\usepackage{amssymb}
\usepackage{ascmac}
\usepackage{bm}
\usepackage{mathrsfs}
\usepackage{cancel}
\usepackage{color}
\usepackage{comment}
\usepackage{caption,latexsym,amsfonts,mathtools,here}
\usepackage{braket}
\usepackage{slashed}
\usepackage[colorlinks=true,allcolors=blue,linktocpage=true]{hyperref}
\usepackage[dvipsnames]{xcolor}
\usepackage[
  backend=biber,
  sorting=none,
  bibstyle=phys,
  citestyle=numeric-comp,
  biblabel=brackets,
  doi=false, url=true, eprint=true
]{biblatex}
\bibliography{refs}

\numberwithin{equation}{section}

\newcommand{\cS}{\mathcal{S}}
\newcommand{\cU}{\mathcal{U}}
\newcommand{\cV}{\mathcal{V}}
\newcommand{\rh}{\mathrm{h}}
\newcommand{\rB}{\mathrm{B}}
\newcommand{\rE}{\mathrm{E}}
\newcommand{\rH}{\mathrm{H}}
\newcommand{\rU}{\mathrm{U}}
\newcommand{\rT}{\text{T}}

\newcommand{\rc}{\text{c}}
\newcommand{\Up}{\text{up}}
\newcommand{\In}{\text{in}}
\newcommand{\Down}{\text{down}}
\newcommand{\Tr}{\text{Tr}}

\begin{document}
\begin{titlepage}
\begin{flushright}
\end{flushright}

\vspace{50pt}

\begin{center}

{\large{\textbf{Profiles of chiral symmetry breaking in black hole vacua}}}

\vspace{25pt}
{Kimihiro Nomura$^1$ and Daisuke Yoshida$^2$}

\vspace{20pt}

\it {\small$^1$Tsung-Dao Lee Institute, Shanghai Jiao Tong University, Shanghai 201210, China
}\\
\it {\small$^2$Institute for Advanced Research, Nagoya University, Nagoya 464-8601, Japan} \\
\end{center}

\vspace{3cm}
\begin{abstract}
Quantum fields in black hole spacetimes admit several distinct ``vacuum'' states, including the Hartle--Hawking, Unruh, and Boulware states.
We investigate how spontaneous symmetry breaking depends on the choice of vacuum state.
We consider the Gross--Neveu model with discrete chiral symmetry on a two-dimensional Schwarzschild background.
For each state, we numerically solve a self-consistent equation to obtain the radial profile of the fermion mass dynamically generated by symmetry breaking.
In the Hartle--Hawking and Unruh states, Hawking radiation suppresses the mass toward the horizon, with a more pronounced suppression in the former.
However, even in the horizon limit, the mass converges to a nonzero value, and thus the symmetry is not restored, demonstrating the breakdown of the local Tolman temperature approximation.
This near-horizon behavior can be understood analytically in terms of the leading Matsubara pole.
In contrast, the mass in the Boulware state diverges toward the horizon, and we also discuss the asymptotic form of this divergence.

\end{abstract}

\end{titlepage}
\tableofcontents
\section{Introduction}
\label{sec:introduction}

Spontaneous symmetry breaking is ubiquitous in nature and underlies a rich variety of physical phenomena.
For instance, the Higgs mechanism gives masses to elementary particles, while spontaneous chiral symmetry breaking in quantum chromodynamics gives rise to pions and contributes to the masses of hadrons. 
These phenomena exemplify the nontrivial structure of the vacuum in quantum field theory.

Curved spacetime offers a potentially more intriguing arena for the study of spontaneous symmetry breaking, since there is in general no a priori preferred vacuum state.
Indeed, in a black hole spacetime, a naive choice of vacuum would be the Boulware state \cite{Boulware:1974dm, Boulware:1975pe}, which is devoid of particles with respect to static observers at infinity.
This state, however, is singular at the event horizon.
Instead, vacuum states naturally associated with observers freely falling across the horizon give rise to Hawking radiation.
The Hartle--Hawking state \cite{Hartle:1976tp,Israel:1976ur} describes thermal equilibrium with balanced incoming and outgoing radiation fluxes.
The Unruh state \cite{Unruh:1976db}, on the other hand, describes outgoing Hawking radiation in the absence of incoming radiation from infinity and is thus considered more relevant to realistic black holes formed by gravitational collapse \cite{Fulling:1977zs,Candelas:1980zt, Gralla:2026yvj}.
It is therefore of particular interest to ask how spontaneous symmetry breaking manifests itself in black hole spacetimes and how it depends on the choice among these states.

In an interacting scalar field theory, Hawking \cite{Hawking:1980ng} suggested a nontrivial radial variation of the vacuum expectation value around a black hole with outgoing radiation.
Moss \cite{Moss:1984zf} subsequently investigated the formation of phase-transition bubbles around black holes using the thin-wall approximation.
More recently, the phase structure of quantum fields in black hole spacetimes has been studied analytically and numerically for both fermionic theories \cite{Flachi:2011sx, DeMott:2022qux} and scalar field theories \cite{Benic:2016kdk, Quinta:2019hrf}.
These studies have exploited the thermal equilibrium properties of the Hartle--Hawking state.
The Unruh state, however, is not in thermal equilibrium.
These considerations motivate us to investigate spontaneous symmetry breaking in black hole spacetimes quantitatively, treating the Boulware, Hartle--Hawking, and Unruh states within a unified framework.

In this paper, we investigate the Gross--Neveu model \cite{Gross:1974jv} in a two-dimensional Schwarzschild spacetime.
In this model, the classical action describes massless fermions with a discrete chiral symmetry. 
This symmetry, however, can be spontaneously broken by a nonvanishing condensate $\braket{\bar{\psi}\psi}$, thereby dynamically generating a fermion mass.
Although this two-dimensional setup does not directly describe the real world, it provides a useful theoretical framework for at least two reasons.
First, the Gross--Neveu model is renormalizable, and in the limit of a large number $N$ of fermion species, the dynamically generated mass is determined by a simple self-consistent equation.
Second, the two-dimensional Schwarzschild background retains the event horizon, a key geometrical feature underlying Hawking radiation, while avoiding the complications associated with the angular degrees of freedom in four dimensions.
We solve the Dirac equation on the Schwarzschild background and evaluate the fermion condensate in each state. 
We then determine the radial mass profiles by solving the resulting self-consistent equation. 
Our approach does not require the state to be in thermal equilibrium and does not employ any gradient expansion.

In the Gross--Neveu model in flat spacetime at finite temperature, the broken symmetry is restored and the fermion mass vanishes at a critical temperature \cite{Jacobs:1974ys}.
In a black hole spacetime, the Tolman temperature provides a notion of local temperature \cite{Tolman:1930ona}, which increases indefinitely toward the horizon.
A naive extrapolation of this local-temperature argument would suggest that the fermion mass vanishes near the horizon in both the Hartle--Hawking and Unruh states.
By numerically solving the self-consistent equation, we find that the mass is indeed suppressed toward the horizon in both states.
However, the mass approaches a nonzero value at the horizon, rather than vanishing.
We provide an analytical understanding of this horizon limit in terms of the Matsubara pole in the complex frequency plane.
This perspective is useful for seeing that the horizon value of the fermion mass itself is determined by the mass profile throughout the black hole exterior, not merely by local quantities near the horizon.
By contrast, in the Boulware state, we show both numerically and analytically that the mass diverges toward the horizon.

This paper is organized as follows.
In Sec.~\ref{sec:setup}, we introduce the Gross--Neveu model on a two-dimensional Schwarzschild background and derive the self-consistent equation governing the dynamically generated fermion mass. 
In Sec.~\ref{sec:quantizeDirac}, we explicitly perform the quantization of the Dirac field on the Schwarzschild background.
In Sec.~\ref{sec:condensate}, we discuss the fermion condensate and its regularization in the Boulware, Hartle--Hawking, and Unruh states.
We then examine the self-consistent equation in the asymptotic region, where the spacetime becomes flat. 
In Sec.~\ref{sec:profiles}, we numerically solve the self-consistent equation and present the resulting mass profiles in the three states. 
In Sec.~\ref{sec:analytic}, we provide analytical insights into the near-horizon behavior of the mass profiles.
We conclude in Sec.~\ref{sec:conclusion}.
Throughout this paper, the commutator and anticommutator are defined by $[X,Y] \equiv XY - YX$ and $\{ X, Y \} \equiv XY + YX$, respectively.
The Pauli matrices are given by 
\begin{align}
    \sigma_1 =
    \begin{pmatrix}
        0 &1 \\
        1 &0
    \end{pmatrix},
    \qquad 
    \sigma_2 = 
    \begin{pmatrix}
        0 &-i \\
        i &0
    \end{pmatrix},
    \qquad 
    \sigma_3 = 
    \begin{pmatrix}
        1 &0 \\
        0 &-1
    \end{pmatrix}.
    \label{eqPauli}
\end{align}
We denote the gamma matrices in two-dimensional flat spacetime by $\gamma^A$ $(A = 0,1)$, which satisfy $\{ \gamma^A , \gamma^B \} = 2 \eta^{AB}$ with the Minkowski metric $\eta_{AB} = \eta^{AB} = \text{diag}(+1, -1)$.
We use the following representation of the gamma matrices,
\begin{align}
    \gamma^0 = 
    \begin{pmatrix}
        0 &1 \\
        1 &0
    \end{pmatrix} 
    \,, 
    \qquad 
    \gamma^1 = 
    \begin{pmatrix}
        0 &-1 \\
        1 &0
    \end{pmatrix} .
    \label{eqgamma}
\end{align}

\section{Setup}
\label{sec:setup}

\subsection{Schwarzschild background}
\label{subsec:Schwarzschild}

We work in a two-dimensional spacetime that models a Schwarzschild black hole. The metric is
\begin{align}
    ds^2 = g_{\mu\nu} dx^\mu dx^\nu = f(r) \, dt^2 - \frac{1}{f(r)} \, dr^2 \,,
    \qquad 
    f(r) \equiv 1 - \frac{2M}{r} \,, 
    \label{eqmet1}
\end{align}
where $M$ is the black hole mass, or half the Schwarzschild radius.
It is convenient to introduce the tortoise coordinate $r_*$ as 
\begin{align}
    r_* = r + 2M \ln \bigg( \frac{r}{2M} -1  \bigg) \,,
    \label{eqrstar}
\end{align}
in terms of which the metric takes the form
\begin{align}
    ds^2 = f(r) ( dt^2 - dr_*^2) \,.
    \label{eqmet2}
\end{align}
The event horizon is located at $r = 2M$, corresponding to $r_* \to -\infty$.
Throughout this paper, we treat this spacetime as a fixed background.

\subsection{Gross--Neveu model}
\label{subsec:Gross-Neveu}

The action of the Gross--Neveu model with $N$ Dirac fields $\psi_j$ ($j=1, 2, \dots, N$) is given by \cite{Gross:1974jv}
\begin{align}
    S &= \int d^2x \, \sqrt{-g} \, \bigg[ i  \sum_{j=1}^N \bar{\psi}_j \slashed{\nabla} \psi_j
     + \frac{\lambda}{2N} \bigg( \sum_{j=1}^N \bar{\psi}_j \psi_j \bigg)^2  \, \bigg]\,, 
     \label{eqSGN1}
\end{align}
where $\bar{\psi}_j = \psi_j^\dag \gamma^0$ denotes the Dirac conjugate, $\lambda$ is a dimensionless four-fermion coupling, and $g$ is the determinant of the metric $g_{\mu\nu}$. 
We use the notation $\slashed{\nabla} = {e_A}^\mu \gamma^A \nabla_\mu$ with $\nabla_\mu = \partial_\mu + (1/8) \omega_{\mu A B} [\gamma^A, \gamma^B]$. Here, ${e_A}^\mu$ and $\omega_{\mu A B}$ denote the zweibein and the spin connection, respectively, and are defined in Appendix \ref{app:derivationDiraceq}.
(For the treatment of Dirac fields in curved spacetime, see, e.g., Refs.~\cite{parker2009quantum,Collas:2018jfx}.)
The above action is invariant under the discrete chiral transformation $\psi_j \to \gamma_5 \psi_j$, where $\gamma_5 \equiv \gamma^0 \gamma^1$, under which $\bar{\psi}_j \psi_j \to - \bar{\psi}_j \psi_j$. 
This symmetry forbids an explicit fermion mass term of the form $m \bar{\psi}_j \psi_j$ in the classical action.

A conventional method for analyzing this model is to introduce an auxiliary scalar field $\sigma$ and rewrite the action as
\begin{align}
    S = \int d^2 x \sqrt{-g} \, \bigg[ i \sum_{j=1}^N \bar{\psi}_j \slashed{\nabla} \psi_j 
    - \sigma \sum_{j=1}^N \bar{\psi}_j \psi_j 
    - \frac{N}{2\lambda} \sigma^2 \bigg] \,.
    \label{eqSGN2}
\end{align}
Varying the action with respect to $\sigma$ yields the equation $\sigma = -(\lambda / N) \sum_{j=1}^N \bar{\psi}_j \psi_j$. 
Substituting this expression back into the action \eqref{eqSGN2} recovers the original action \eqref{eqSGN1}. 
Since the action is quadratic in $\sigma$, eliminating $\sigma$ in this way is equivalent to integrating it out in the path integral.
We assume that the vacuum expectation value $\braket{\bar{\psi}_j \psi_j}$ is  independent of $j$, implying $\braket{\sigma} = - \lambda \braket{\bar{\psi}_j \psi_j}$.
Note that this expectation value can in general depend on the spacetime position.

We now consider the large $N$ limit with $\lambda$ held fixed.
In the standard $1/N$ expansion, fluctuations of the auxiliary field $\sigma$ around its expectation value are of order $N^{-1/2}$~\cite{Moshe:2003xn}.
At leading order in the $1/N$ expansion, we can therefore replace the auxiliary field by its expectation value $\braket{\sigma(x)}$, which we henceforth denote simply by $\sigma(x)$.
Omitting the term independent of the fermion fields, we obtain the following action for the fermions,
\begin{align}
    S \simeq \int d^2 x \sqrt{-g} \, \bigg[ \sum_{j=1}^N \bar{\psi}_j (i\slashed{\nabla} - \sigma(x)) \psi_j \bigg] \,.
    \label{eqMFA}
\end{align}
This is the action of free fermions $\psi_j$ with a position-dependent mass $\sigma(x)$.

The above discussion suggests that the profile of $\sigma(x)$ can be determined by solving the equation
\begin{align}
    - \frac{\sigma(x)}{\lambda} = \braket{ \bar{\psi} \psi}_\sigma \! (x)\,.
    \label{eqSC}
\end{align}
On the right-hand side, $\braket{ \bar{\psi} \psi}_\sigma \! (x)$ denotes the expectation value of the composite field $\bar{\psi}(x) \psi(x)$ evaluated in a given state, assuming that the fermion $\psi$ has a position-dependent mass $\sigma(x)$. 
(Hereafter, we omit the fermion species index $j$.)
The resulting profile $\braket{ \bar{\psi} \psi}_\sigma (x)$ and the assumed mass profile $\sigma(x)$ must satisfy Eq.~\eqref{eqSC}.
Therefore, Eq.~\eqref{eqSC} provides a self-consistent equation for $\sigma(x)$. A nonvanishing solution to this equation signifies the spontaneous breaking of the discrete chiral symmetry and the associated generation of the fermion mass.

\section{Quantization of a Dirac field}
\label{sec:quantizeDirac}

In this section, we quantize the Dirac field described by the action \eqref{eqMFA} on the two-dimensional Schwarzschild background.

\subsection{Dirac equation}
\label{subsec:DiracEquation}

The action \eqref{eqMFA} yields the Dirac equation
\begin{align}
    (i \slashed{\nabla} - \sigma(x)) \, \psi(x) &= 0 \,.
    \label{eqDE1}
\end{align}
As shown in Appendix \ref{app:derivationDiraceq}, in two spacetime dimensions this equation can be written as
\begin{align}
    \bigg[ i \, \gamma^A {e_A}^\mu \partial_\mu 
    + \frac{i}{2\sqrt{-g}} \gamma^A  \partial_\mu (\sqrt{-g} \, {e_A}^\mu ) - \sigma (x) \bigg] \psi(x) &= 0 \,. 
    \label{eqDE2}
\end{align}
In the $(t,r_*)$ coordinates, in which the metric takes the form \eqref{eqmet2}, the zweibein components can be chosen as ${e_0}^t = {e_1}^{r_*} = f^{-1/2}(r)$ and ${e_0}^{r_*} = {e_1}^t = 0$.
With the rescaled Dirac field defined by
\begin{align}
    \chi(t,r_*) \equiv f^{1/4}(r)\, \psi (t,r_*)\,,
    \label{eqdefchi}
\end{align}
the Dirac equation \eqref{eqDE2} reduces to
\begin{align}
    [i \, \gamma^0 \partial_t + i\, \gamma^1 \partial_{r_*} - \tilde{\sigma}(r_*) ] \chi (t,r_*)  &= 0 \,,
    \label{eqDE3}
\end{align}
where
\begin{align}
    \tilde{\sigma}(r_*) \equiv \sqrt{f(r)} \, \sigma(r_*) \,. 
    \label{eqdefsigmatilde}
\end{align}
Here and throughout the rest of this paper, we assume that the mass $\sigma$ depends only on the radial coordinate $r_*$.
Note that Eq.~\eqref{eqDE3} takes the form of the Dirac equation in flat spacetime with a position-dependent ``effective'' mass $\tilde{\sigma}(r_*)$.

For later use, we define the inner product of two Dirac fields $\psi$ and $\psi'$ as
\begin{align}
    ( \psi' | \psi ) \equiv 
    \int d\Sigma_\mu \, \bar{\psi'}(x) \, {e_A}^\mu \gamma^A \, \psi (x)\,,
    \label{eqdefip}
\end{align}
where the integral is taken over a Cauchy surface.
For two solutions of the Dirac equation \eqref{eqDE1}, this inner product is independent of the choice of Cauchy surface, provided that the boundary terms vanish.
On a Cauchy surface of constant $t$, the surface element is given by $d\Sigma_\mu = dr_* \sqrt{f(r)} \, n_\mu$, where $n_\mu = (\sqrt{f(r)},0)$ is the unit normal covector.
In terms of the rescaled fields $\chi = f^{1/4}(r) \, \psi$ and $\chi' = f^{1/4}(r) \, \psi'$, the inner product becomes
\begin{align}
    ( \psi' | \psi )
    = \int_{-\infty}^{\infty} dr_* \, \chi^{\prime\dagger} (t,r_*) \, \chi (t,r_*)
    \,.
    \label{eqip2}
\end{align}
The self-consistent equation \eqref{eqSC} can also be expressed in terms of the rescaled quantities as
\begin{align}
    - \frac{\tilde{\sigma}(r_*)}{\lambda} = \braket{ \bar{\chi} \chi }_{\tilde{\sigma}} \! (r_*) \,,
    \label{eqchisce}
\end{align}
where the subscript $\tilde{\sigma}$ indicates that the  expectation value is evaluated for the field $\chi$ with the effective mass $\tilde{\sigma}(r_*)$.

We decompose the rescaled field $\chi(t, r_*)$ into Fourier modes as
\begin{align}
    \chi(t, r_*) 
    &= \int_0^{\infty}
    d\omega \, \big[ e^{-i\omega t} \, \chi_\omega(r_*) + e^{+i\omega t} \, {\eta}_{\omega}(r_*) \big] \,,
    \label{eqchiFT}
\end{align}
where $\chi_\omega(r_*)$ and $\eta_\omega(r_*)$ are the radial parts of the positive- and negative-frequency modes, respectively.
In the gamma-matrix representation \eqref{eqgamma}, the Dirac equation for the positive-frequency radial mode $\chi_\omega(r_*) \equiv (\chi^+_\omega (r_*) , \chi^-_\omega (r_*) )^\mathrm{T}$ reads 
\begin{align}
   i \, \frac{d}{dr_*}
   \begin{pmatrix}
       \chi^+_\omega (r_*) \\
       \chi^-_\omega (r_*)
   \end{pmatrix}
   = 
   \begin{pmatrix}
        - \omega    & \tilde{\sigma}(r_*) \\
        - \tilde{\sigma}(r_*) &\omega
   \end{pmatrix}
   \begin{pmatrix}
       \chi^+_\omega (r_*) \\
       \chi^-_\omega (r_*)
   \end{pmatrix}\,.
   \label{eqDirPos}
\end{align}
We expect the physical mass $\sigma(r_*)$ to approach a constant $\sigma_\infty$ at infinity $r_* \to +\infty$. 
On the other hand, in the horizon limit $r_* \to -\infty$ (or equivalently $f(r) \to 0$), we assume that $\sigma(r_*)$ remains bounded or diverges more slowly than $f^{-1/2}(r)$.
The effective mass $\tilde{\sigma}(r_*) = \sqrt{f(r)}\,\sigma(r_*)$ is thus assumed to have the following asymptotic behavior,
\begin{align}
    \tilde{\sigma} (r_*) \to 
    \begin{cases}
        0 \,, &(r_* \to -\infty) \\
        \sigma_\infty \,, &(r_* \to +\infty) \,.
    \end{cases}
    \label{eqsigmaasy}
\end{align}
Under this assumption, the general solution in the horizon limit $r_* \to -\infty$ takes the asymptotic form
\begin{align}
    \begin{pmatrix}
    \chi^+_{\omega}(r_*) \\ \chi^-_{\omega}(r_*)
    \end{pmatrix} 
    \xrightarrow{r_* \to -\infty} 
    \begin{pmatrix}
        A \, e^{i \omega r_*} \\
        B \, e^{-i \omega r_*}
    \end{pmatrix} \,,
    \label{eqchihor}
\end{align}
where $A$ and $B$ are arbitrary coefficients. 
At infinity $r_* \to + \infty$, the asymptotic behavior of the solutions differs between the two regimes $\omega > \sigma_\infty$ and $\omega < \sigma_\infty$.
In the asymptotic expressions at spatial infinity, we display only the leading terms in the exponents.
For $\omega > \sigma_\infty$, we define 
\begin{align}
    k \equiv \sqrt{\omega^2 - \sigma_\infty^2} \,,
    \label{defk}
\end{align}
and the general solution asymptotically takes the form
\begin{align}
    \begin{pmatrix}
    \chi^+_{\omega}(r_*) \\ \chi^-_{\omega}(r_*)
    \end{pmatrix} 
    \xrightarrow{r_* \to +\infty} 
    C \begin{pmatrix}
        e^{ikr_*} \\
        \frac{\sigma_\infty}{\omega + k} e^{ikr_*}
    \end{pmatrix}
    + D \begin{pmatrix}
        \frac{\sigma_\infty}{\omega + k} e^{-ikr_*} \\
         e^{-ikr_*}
    \end{pmatrix} 
    \label{eqchiinf1}
\end{align}
with arbitrary coefficients $C$ and $D$. 
For $\omega < \sigma_\infty$, we instead define 
\begin{align}
    \rho \equiv \sqrt{\sigma_\infty^2 - \omega^2} \,,
    \label{defrho}
\end{align}
and the asymptotic solution is expressed as
\begin{align}
    \begin{pmatrix}
    \chi^+_{\omega}(r_*) \\ \chi^-_{\omega}(r_*)
    \end{pmatrix} 
    \xrightarrow{r_* \to +\infty} 
    C \begin{pmatrix}
        e^{- \rho r_*} \\
       \frac{\sigma_\infty}{\omega + i \, \rho} e^{-\rho r_*}
    \end{pmatrix}
    + D \begin{pmatrix}
        \frac{\sigma_\infty}{\omega + i \, \rho} e^{\rho r_*} \\
        e^{\rho r_*}
    \end{pmatrix} \,.
    \label{eqchiinf2}
\end{align}

\subsection{Mode expansion and canonical quantization}
\label{subsec:ModeExpansion}

For a given $\omega$, the Dirac equation \eqref{eqDirPos} 
admits two linearly independent solutions.
We introduce the conventional ``in'' and ``up'' modes as follows.

\begin{figure}[t]
    \centering
    \includegraphics[width=0.6\textwidth]{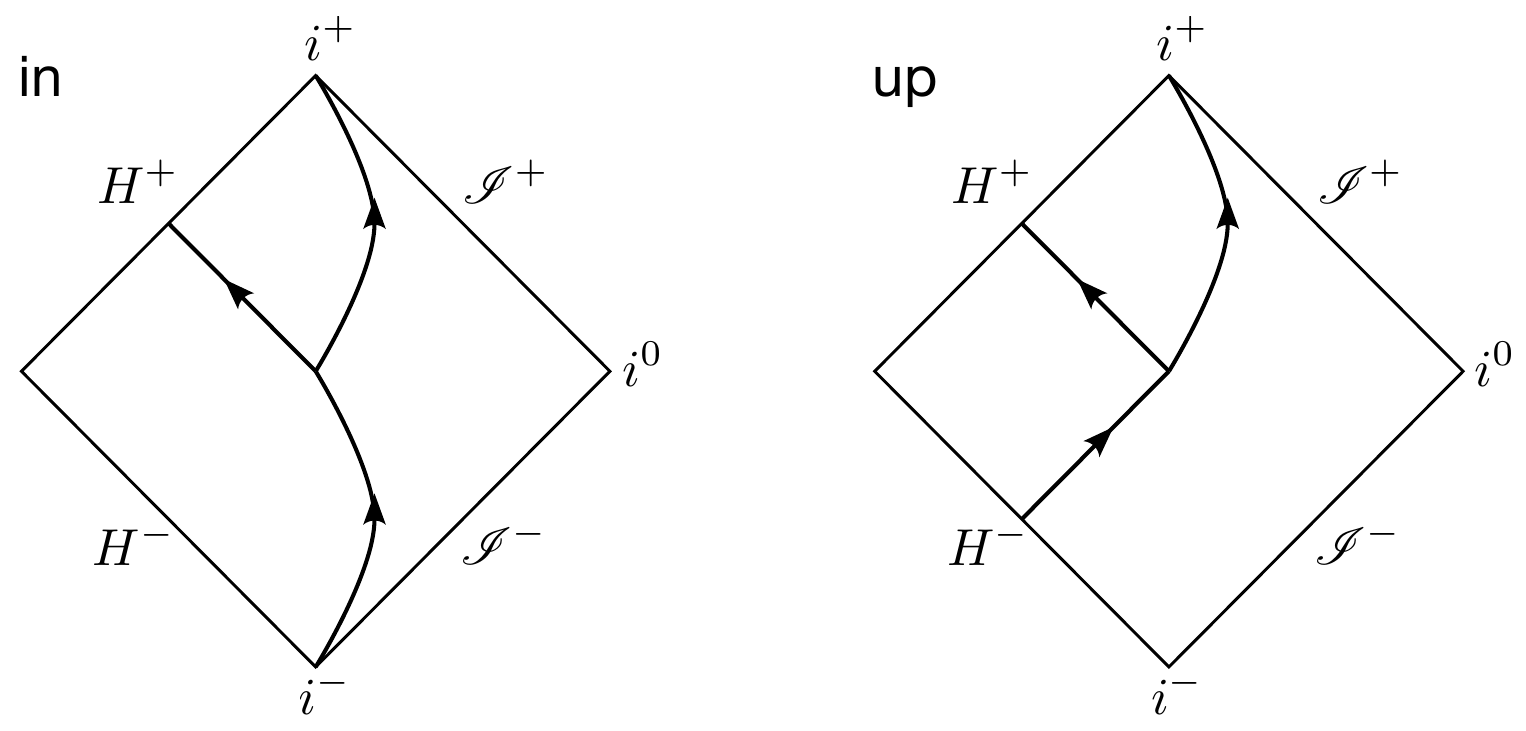}
    \caption{Schematic illustration of the in and up modes in the conformal diagram of the black hole exterior. 
    The in modes come from the asymptotic region (past timelike infinity $i^-$), whereas the up modes come from the past horizon $H^-$.
    }
    \label{fig:inup}
\end{figure}

The ``in'' modes $\chi^\In_\omega(r_*)$ are defined as the solutions that are purely ingoing near the horizon. 
Physically, they describe waves incident from the asymptotic region, which are partially reflected back to infinity and partially transmitted through the future event horizon, as illustrated in the left panel of Fig.~\ref{fig:inup}.
This definition corresponds to setting $A = 0$ in Eq.~\eqref{eqchihor}. For $\omega > \sigma_\infty$, the asymptotic form of the in modes is given by 
\begin{align}
    \chi^\In_\omega (r_*) \equiv 
    \begin{pmatrix}
        \chi^{\In +}_\omega (r_*)  \\
        \chi^{\In -}_\omega (r_*) 
    \end{pmatrix}
    \to \mathcal{N}^\In_\omega \cdot
    \begin{cases}
        \begin{pmatrix}
            0 \\
            B^\In_\omega \, e^{- i \omega r_*} 
        \end{pmatrix}\,, 
        &(r_* \to -\infty) \\
        \begin{pmatrix}
        C^\In_\omega e^{ikr_*} + \frac{\sigma_\infty}{\omega + k} e^{-ikr_*}\\
        C^\In_\omega \frac{\sigma_\infty}{\omega + k} e^{ikr_*} +  e^{-ikr_*}
        \end{pmatrix} \,,
        &(r_* \to + \infty)
    \end{cases}
    \label{eqchiin1}
\end{align}
where $\mathcal{N}^\In_\omega$ is the normalization constant to be specified later, and the coefficients $B^\In_\omega$ and $C^\In_\omega$ are determined by solving the Dirac equation. 
For $\omega < \sigma_\infty$, one might attempt to define the in modes by replacing $k$ with $i\rho$ in Eq.~\eqref{eqchiin1}. However, such modes necessarily contain an exponentially growing component proportional to $e^{+\rho r_*}$ at infinity, rendering them non-normalizable.
Thus, the in modes are included in the mode expansion of 
the field only for $\omega > \sigma_\infty$.

The ``up'' modes $\chi^\Up_\omega (r_*)$ are defined as the solutions that are purely outgoing at infinity. 
We can interpret the up modes as waves originating from the past event horizon, which are partially reflected to the future horizon and partially transmitted to the asymptotic region, as shown in the right panel of Fig.~\ref{fig:inup}. 
This definition corresponds to setting $D = 0$ in Eqs.~\eqref{eqchiinf1} and \eqref{eqchiinf2}. 
For $\omega > \sigma_\infty$, the asymptotic form of the up modes is expressed as 
\begin{align}
    \chi^\Up_\omega (r_*) \equiv 
    \begin{pmatrix}
        \chi^{\Up +}_\omega (r_*) \\
        \chi^{\Up -}_\omega (r_*)
    \end{pmatrix}
    \to 
    \mathcal{N}^\Up_\omega \cdot 
    \begin{cases}
        \begin{pmatrix}
            e^{i \omega r_*} \\
            B^\Up_\omega \, e^{-i\omega r_*}
        \end{pmatrix} \,,
        &(r_* \to -\infty)\\
        \begin{pmatrix}
            C^\Up_\omega \, e^{ikr_*} \\
            C^\Up_\omega \, \frac{\sigma_\infty}{\omega + k} \, e^{ikr_*} 
        \end{pmatrix} \,,
        &(r_* \to + \infty) \,.
    \end{cases}
    \label{eqchiup1}
\end{align}
For $\omega < \sigma_\infty$, the up modes can be defined as decaying exponentially at infinity,
\begin{align}
    \chi^\Up_\omega (r_*) \equiv 
    \begin{pmatrix}
        \chi^{\Up +}_\omega (r_*) \\
        \chi^{\Up -}_\omega (r_*)
    \end{pmatrix}
    \to 
    \mathcal{N}^\Up_\omega \cdot 
    \begin{cases}
        \begin{pmatrix}
            e^{i \omega r_*} \\
            B^\Up_\omega \, e^{-i\omega r_*}
        \end{pmatrix} \,,
        &(r_* \to -\infty)\\
        \begin{pmatrix}
            C^\Up_\omega \, e^{-\rho r_*} \\
            C^\Up_\omega \, \frac{\sigma_\infty}{\omega + i \rho} \, e^{- \rho r_*} 
        \end{pmatrix} \,,
        &(r_* \to + \infty) \,.
    \end{cases}
    \label{eqchiup2}
\end{align}
In Eqs.~\eqref{eqchiup1} and \eqref{eqchiup2}, $\mathcal{N}^\Up_\omega$ is the normalization constant specified later, and $B^\Up_\omega$ and $C^\Up_\omega$ are the coefficients determined by solving the Dirac equation. 

The coefficients $B^\In_\omega$, $C^\In_\omega$, $B^\Up_\omega$, and $C^\Up_\omega$ introduced above are not independent. 
We note that, for any two solutions $\chi_\omega(r_*)$ and $\chi'_\omega(r_*)$ of the Dirac equation with the same $\omega$, the combination $\chi^{\prime\dagger}_\omega(r_*) \gamma^0 \gamma^1 \chi_\omega(r_*)$ is independent of $r_*$. Evaluating this combination for the pairs $(\chi_\omega, \chi'_\omega) = (\chi^\In_\omega, \chi^\In_\omega), (\chi^\Up_\omega, \chi^\Up_\omega), (\chi^\Up_\omega, \chi^\In_\omega)$ in both asymptotic regions $r_* \to \pm \infty$, we obtain the following relations for $\omega > \sigma_\infty$, 
\begin{align}
    1 - |C^\In_\omega|^2 &= \frac{1}{2} \bigg( 1 + \frac{\omega}{k} \bigg) |B^\In_\omega|^2 \,,
    \label{eqWronsk1}\\
    |C^\Up_\omega|^2 &= \frac{1}{2} \bigg( 1 + \frac{\omega}{k} \bigg) ( 1 - |B^\Up_\omega|^2 ) \,,
    \label{eqWronsk2}\\
    C^{\In *}_\omega C^\Up_\omega &= - \frac{1}{2} \bigg( 1 + \frac{\omega}{k} \bigg) B^{\In *}_\omega B^\Up_\omega \,.
    \label{eqWronsk3}
\end{align}
Combining these relations also yields 
\begin{align}
    1 - |B^\Up_\omega|^2 &= \frac{1}{2} \bigg( 1 + \frac{\omega}{k} \bigg) |B^\In_\omega|^2 \,,
    \label{eqWronsk3-3}\\
    |C^\Up_\omega|^2 &= \frac{1}{2} \bigg( 1 + \frac{\omega}{k} \bigg) (1 - |C^\In_\omega|^2) \,.
    \label{eqWronsk3-2}
\end{align}
For $\omega < \sigma_\infty$, only the up modes are taken into account, and it follows that
\begin{align}
    |B^\Up_\omega|^2 = 1\,. 
    \label{eqWronsk4}
\end{align}
In both frequency regimes, we define the greybody factor $\Gamma_\omega$ as
\begin{align}
    \Gamma_\omega \equiv 1 - |B^\Up_\omega|^2 \,.
    \label{eqGreybody}
\end{align}
It follows from Eq.~\eqref{eqWronsk4} that $\Gamma_\omega = 0$ for $\omega < \sigma_\infty$, whereas Eq.~\eqref{eqWronsk2} gives $\Gamma_\omega = 2|C^\Up_\omega|^2 k/(\omega + k)$ for $\omega > \sigma_\infty$.

So far, we have considered the positive-frequency modes $\chi^a_\omega(r_*)$ ($a=\In,\Up$) in Eq.~\eqref{eqchiFT}.
The corresponding negative-frequency modes $\eta^a_\omega(r_*)$ can be defined by charge conjugation of $\chi^a_\omega(r_*)$, i.e., $\eta^a_\omega(r_*) \equiv C \bar{\chi}_\omega^{a \rT}(r_*)$, where $C$ is the charge conjugation matrix.\footnote{The charge conjugation matrix $C$ is defined to satisfy $C^{-1} \gamma^A C = - (\gamma^A)^\rT$.}
In the gamma-matrix representation \eqref{eqgamma}, we can take $C = \sigma_2$, which yields $\eta^a_\omega(r_*) = -i \sigma_3 \chi^{a *}_\omega(r_*)$.

We have now constructed all the independent modes $\chi^a_\omega (r_*)$ and $\eta^a_\omega (r_*)$ ($a = \In, \Up$).
Recalling the Fourier decomposition \eqref{eqchiFT}, we obtain the mode expansion of the rescaled field $\chi$ as
\begin{align}
    \chi(t,r_*) &= \int_{\sigma_{\infty}}^\infty d\omega \big[ b^\In_\omega \, \chi^\In_\omega(r_*) \, e^{-i\omega t}
    + d^{\In \dagger}_\omega \, 
    \eta^\In_{\omega}(r_*) \, e^{+i\omega t}
    \big] 
    \notag \\
    &\quad 
    + \int_{0}^\infty d\omega \big[ b^\Up_\omega \, \chi^\Up_\omega(r_*) \, e^{-i\omega t}
    + d^{\Up \dagger}_\omega \, 
    \eta^\Up_{\omega}(r_*) \, e^{+i\omega t}
    \big]  \,.
    \label{eqexpchi}
\end{align}
Here, we have introduced the coefficients $b^a_\omega$ and $d^{a \dagger}_\omega$ ($a = \In, \Up$), which are promoted to operators upon quantization.
Note that the in modes are included only for $\omega > \sigma_\infty$, as already mentioned.
The original Dirac field $\psi$ can then be expanded as 
\begin{align}
    \psi(t,r_*) = \int_{\sigma_{\infty}}^\infty d\omega \big[ b^\In_\omega \, U^\In_\omega(t,r_*) + d^{\In \dagger}_\omega \, V^\In_\omega(t,r_*) \big] 
    + \int_{0}^\infty d\omega \big[ b^\Up_\omega \, U^\Up_\omega(t,r_*) + d^{\Up \dagger}_\omega \, V^\Up_\omega(t,r_*) \big] \,,
    \label{eqexppsi}
\end{align}
where $U^a_\omega (t,r_*)$ and $V^a_\omega (t,r_*)$ ($a = \In, \Up$) are the positive- and negative-frequency mode functions, respectively, defined by
\begin{align}
    U^a_\omega(t,r_*) \equiv f^{-1/4} (r) \, \chi^a_\omega (r_*) \, e^{-i\omega t} \,,
    \qquad 
    V^a_\omega(t,r_*) \equiv f^{-1/4} (r) \, {\eta}^a_{\omega} (r_*) \, e^{+i\omega t}\,.
    \label{eqdefUa}
\end{align}

In Eqs.~\eqref{eqchiin1}--\eqref{eqchiup2}, we have introduced the normalization constants $\mathcal{N}^\In_\omega$ and $\mathcal{N}^\Up_\omega$. 
We choose the normalization constants such that the mode functions $U^a_\omega(t,r_*)$ and $V^a_\omega(t,r_*)$ satisfy the following orthonormality conditions:
\begin{align}
    ( U^a_\omega | U^{a'}_{\omega'} ) = ( V^a_\omega | V^{a'}_{\omega'} ) = \delta_{aa'} \, \delta (\omega - \omega') \,,
    \qquad
    ( U^a_\omega | V^{a'}_{\omega'} ) = 0\,,
    \label{eqortho1}
\end{align}
where $\delta_{aa'}$ is the Kronecker delta and $\delta(\omega - \omega')$ is the Dirac delta function.
The orthogonality of these modes and the choice of the normalization constants are discussed in Appendix~\ref{app:normalization}.
In particular, we obtain
\begin{align}
    |\mathcal{N}^\In_\omega|^2 = \frac{1}{4\pi} \bigg( 1 + \frac{\omega}{k} \bigg) \,, \qquad
    |\mathcal{N}^\Up_\omega|^2 = \frac{1}{2\pi} \,.
    \label{eqnorm}
\end{align}
Using the orthonormality conditions, we can extract the coefficients $b^a_\omega$ and $d^a_\omega$ from the mode expansion \eqref{eqexppsi} as
\begin{align}
    b^a_\omega = (U^a_\omega | \psi) \,, 
    \qquad 
    d^a_\omega = (\psi | V^a_\omega) \,.
    \label{eqbd}
\end{align}

Writing the action \eqref{eqMFA} as $S = \int dt \, dr_* \, \mathcal{L}$, we define the conjugate momentum $\pi$ of the Dirac field $\psi$ using the left Grassmann derivative as
\begin{align}
    \pi(t,r_*) \equiv \frac{\partial}{\partial (\partial_t \psi)} \mathcal{L} = - i \, {e_{A}}^t \sqrt{-g} \, \bar{\psi}(t,r_*) \, \gamma^A
    = -i \sqrt{f(r)} \, \psi^\dagger(t,r_*) \,.
    \label{eqdefpi}
\end{align}
Canonical quantization is performed by imposing the equal-time anticommutation relations between $\psi$ and $\pi$ as
\begin{align}
    \{ \psi(t,r_*) , \pi(t,r_*') \} &= -i \, \delta(r_* - r_*') \,,
    \qquad 
    \{ \psi(t,r_*) , \psi(t,r_*') \} = 
    \{ \pi(t,r_*) , \pi(t,r_*') \} = 0 \,.
    \label{eqanticom1}
\end{align}
Using Eqs.~\eqref{eqbd} and \eqref{eqortho1}, we obtain the anticommutation relations for $b^a_\omega$ and $d^a_\omega$ as
\begin{align}
    \{ b^{a}_\omega \,, b^{a' \dagger}_{\omega'} \}
    = \{ d^{a}_\omega \,, d^{a' \dagger}_{\omega'} \}
        = \delta_{aa'} \delta(\omega - \omega') \,,
    \label{eqquant4}
\end{align}
with all other anticommutators vanishing.
These operators are associated with the mode functions $U^a_\omega(t, r_*)$ and $V^a_\omega(t, r_*)$ of positive and negative frequency, respectively, with respect to $t$.
Thus, $b^a_\omega$ ($b^{a\dagger}_\omega$) and $d^a_\omega$ ($d^{a\dagger}_\omega$) are interpreted as the annihilation (creation) operators for fermions and antifermions, respectively, as seen by a static observer.

\section{Fermion condensate in different vacuum states}
\label{sec:condensate}

\subsection{Characterization of different vacuum states}
\label{subsec:VacuumStates}

In the literature on quantum field theory in black hole spacetimes, three kinds of ``vacuum'' states are often discussed: the Boulware, Hartle--Hawking, and Unruh states \cite{Candelas:1980zt,Birrell:1982ix}.
These states can be characterized in terms of the expectation values of the number operators $b^{a \dagger}_\omega b^{a}_\omega$ and $d^{a \dagger}_\omega d^{a}_\omega$ ($a = \In,\Up$) as follows.

The Boulware state \cite{Boulware:1974dm, Boulware:1975pe}, denoted by $\ket{\rB}$ in this paper, is defined as the state annihilated by the annihilation operators $b^{a}_\omega$ and $d^{a}_\omega$ for both $a = \In$ and $\Up$. 
This implies that the Boulware state is the zero-particle state for a static observer,
\begin{align}
    \braket{\rB | \, b^{a \dagger}_\omega \, b^{a}_{\omega'} \, | \rB} = 
    \braket{\rB | \, d^{a \dagger}_\omega \, d^{a}_{\omega'} \, | \rB} = 0\,,
    \label{eqdefBvac}
\end{align}
for both $a = \In$ and $\Up$. 
This state might thus appear to be a natural candidate for the ``vacuum'' state.
However, it is known that the expectation value of the energy-momentum tensor of quantum fields in this state is singular at the horizon \cite{Fulling:1977zs, Candelas:1980zt}. 
This motivates us to investigate whether the fermion condensate $\braket{\bar{\psi} \psi}$ and the associated dynamically generated mass $\sigma(r_*)$ also exhibit singular behavior near the horizon in this state. 

The singular behavior of the Boulware state at the horizon is related to its definition as a vacuum with respect to the Schwarzschild time coordinate $t$, which is singular at the horizon.
By contrast, Kruskal coordinates are introduced so as to be regular across the horizons.
The Hartle--Hawking state $\ket{\rH}$ \cite{Hartle:1976tp} is defined as the state annihilated by all annihilation operators associated with modes of positive frequency with respect to the Kruskal coordinates on both the past and future horizons.
As a consequence, a static observer sees a thermal spectrum of fermions and antifermions in this state, as shown in Appendix~\ref{app:Kruskal},
\begin{align}
    \braket{\rH | \, b^{a \dagger}_\omega \, b^{a}_{\omega'} \, | \rH} = 
    \braket{\rH | \, d^{a \dagger}_\omega \, d^{a}_{\omega'} \, | \rH} 
    &=
    n_\omega \, \delta(\omega - \omega') \,,
    \label{eqdefHvac}
\end{align}
for both $a = \In$ and $\Up$, where $n_\omega$ denotes the Fermi distribution function at the Hawking temperature $T_\rH \equiv (8 \pi M)^{-1}$,
\begin{align}
    n_\omega = \frac{1}{e^{\omega / T_\rH} + 1} =
    \frac{1}{e^{8\pi M \omega} + 1} \,. 
    \label{eqfermi}
\end{align}
This state describes a black hole in thermal equilibrium, where the outgoing flux from the black hole is balanced by the incoming flux from infinity.

Finally, the Unruh state $\ket{\rU}$ \cite{Unruh:1976db} is the state annihilated by the annihilation operators associated with the mode functions $U^\In_\omega(t,r_*)$ and $V^\In_\omega(t,r_*)$ for the in modes, and with the Kruskal mode functions for the up modes. 
To a static observer, this state appears to contain no particles in the in modes, whereas the up modes exhibit a thermal spectrum,
\begin{align}
    \braket{\rU | \, b^{\In \dagger}_\omega \, b^{\In}_{\omega'} \, | \rU}
    = \braket{\rU | \, d^{\In \dagger}_\omega \, d^{\In}_{\omega'} \, | \rU}
    = 0 \,,
    \qquad 
    \braket{\rU | \, b^{\Up \dagger}_\omega \, b^{\Up}_{\omega'} \, | \rU} 
    = \braket{\rU | \, d^{\Up \dagger}_\omega \, d^{\Up}_{\omega'} \, | \rU} 
    =
    n_\omega \, \delta(\omega - \omega') \,.
    \label{eqdefUvac}
\end{align}
This state is regular on the future horizon and has an outgoing flux without any incoming flux from infinity. It is therefore regarded as a more natural ``vacuum'' state for a black hole formed by gravitational collapse \cite{Fulling:1977zs, Candelas:1980zt, Gralla:2026yvj}.

\subsection{Regularized condensate}
\label{subsec:Regularization}

Our task is to evaluate the fermion condensate $\braket{ \bar{\psi}(x) \, \psi(x) }$ in the states described above.
However, a direct evaluation at a single spacetime point $x$ leads to a formal divergence. 
Thus, we first consider the expectation value of the spinor trace of the commutator $[\psi(x),\bar{\psi}(x')]$ at two distinct spacetime points $x$ and $x'$, subtract its short-distance divergence, and then take the coincidence limit $x'\to x$.
Specifically, we take the two points to have the same radial coordinate $r_*$ but a small time separation $\varepsilon = t - t'$.
Using the mode expansion \eqref{eqexpchi} for the rescaled field $\chi$ and the properties of the three states given in Eqs.~\eqref{eqdefBvac}, \eqref{eqdefHvac}, and \eqref{eqdefUvac}, we obtain 
\begin{align}
    \frac{1}{2} \, \Tr \braket{\rB | [ \chi(t,r_*), \bar{\chi}(t', r_*) ] | \rB} 
    &= \int_0^\infty d\omega \, [ \mathcal{S}^\In_\omega (r_*) + \mathcal{S}^\Up_\omega (r_*) ] \cos (\omega \varepsilon) \,,
    \label{eqcondB}\\
    \frac{1}{2} \, \Tr \braket{\rH | [ \chi(t,r_*), \bar{\chi}(t', r_*) ] | \rH} 
    &= \int_0^\infty d\omega \, \tanh (4\pi M \omega) [ \mathcal{S}^\In_\omega (r_*) + \mathcal{S}^\Up_\omega (r_*) ] \cos (\omega \varepsilon) \,,
    \label{eqcondH}\\
    \frac{1}{2} \, \Tr \braket{\rU | [ \chi(t,r_*), \bar{\chi}(t', r_*) ] | \rU} 
    &= \int_0^\infty d\omega \, [ \mathcal{S}^\In_\omega (r_*) + \tanh (4\pi M \omega) \mathcal{S}^\Up_\omega (r_*) ] \cos (\omega \varepsilon) \,.
    \label{eqcondU}
\end{align}
Here, the spectral functions $\mathcal{S}^\In_{\omega}(r_*)$ and $\mathcal{S}^\Up_{\omega}(r_*)$ are defined by
\begin{align}
    \mathcal{S}^\In_\omega (r_*) &\equiv 2 \, \text{Re}[\chi^{\In + *}_\omega (r_*) \, \chi^{\In -}_\omega (r_*) ] \, \theta(\omega - \sigma_\infty) \,,
    \label{defSin}\\
    \mathcal{S}^\Up_\omega (r_*) &\equiv 2 \, \text{Re} [ \chi^{\Up + *}_\omega (r_*) \, \chi^{\Up -}_\omega (r_*) ] \,.
    \label{defSup}
\end{align}
The Heaviside step function $\theta (\omega - \sigma_\infty)$ in Eq.~\eqref{defSin} explicitly indicates that the in modes are included only for $\omega > \sigma_\infty$.
In deriving Eqs.~\eqref{eqcondB}--\eqref{eqcondU},
we have used the relation
$\bar{\eta}^a_\omega \eta^a_\omega
= -\bar{\chi}^a_\omega \chi^a_\omega$,
which follows from charge conjugation.

For any state satisfying the Hadamard condition, the two-point function exhibits a universal short-distance singularity. In a two-dimensional spacetime, the spinor trace of the commutator two-point function behaves in the coincidence limit as \cite{Lewis:2019iwu}
\begin{align}
    \frac{1}{2} \, \Tr \braket{ [ \psi(x), \bar{\psi}(x') ] } 
    \xrightarrow{ x' \to x } 
    &\frac{\sigma}{\pi} K_0 \big( \mu \sqrt{2|\Sigma|} \big) + \text{finite terms}
    \notag \\
    &= 
    - \frac{\sigma}{2\pi} \ln \bigg( \frac{\mu^2 \, |\Sigma| \, e^{2\gamma_\rE}}{2} \bigg) + \text{finite terms}\,,
    \label{eqdiv1}
\end{align}
where $K_0(\cdot)$ denotes the modified Bessel function of the second kind of order zero, $\Sigma$ is Synge's world function (half the squared geodesic interval between $x$ and $x'$), $\mu$ is an arbitrary renormalization scale, and $\gamma_\rE$ is the Euler--Mascheroni constant. 
For the two points separated by the small time interval $\varepsilon = t - t'$, we have $2|\Sigma| \simeq f(r) \, \varepsilon^2$. 
Using the integral representation of the modified Bessel function,
\begin{align}
    K_0(z) = \int_0^\infty du \,
    \frac{\cos(zu)}{\sqrt{u^2 + 1}} \,,
    \qquad z > 0 \,,
    \label{eqBesselK0}
\end{align}
we can then rewrite Eq.~\eqref{eqdiv1} in terms of the rescaled field $\chi = f^{1/4}(r) \,\psi$ as
\begin{align}
    \frac{1}{2} \, \Tr \braket{ [ \chi(t,r_*), \bar{\chi}(t', r_*) ] } 
    \xrightarrow{ t' \to t }
    \frac{\tilde{\sigma}(r_*)}{\pi} \int_0^\infty d\omega \frac{\cos (\omega \varepsilon)}{\sqrt{\omega^2 + f(r) \, \mu^2}}+ \text{finite terms}\,.
     \label{eqdiv2}
\end{align}
Comparing this with Eqs.~\eqref{eqcondB}--\eqref{eqcondU}, we identify 
\begin{align}
    \cS^{\text{(sub)}}_\omega (r_*) \equiv \frac{\tilde{\sigma}(r_*)}{\pi}  \frac{1}{\sqrt{\omega^2 + f(r) \, \mu^2}} 
    \label{eqdiv3}
\end{align}
as the part of the spectral functions that gives rise to  the divergence in the $\omega$-integral.
We can therefore define the regularized fermion condensates by subtracting $\mathcal{S}^{\text{(sub)}}_\omega (r_*) \cos(\omega\varepsilon)$ from the integrands in Eqs.~\eqref{eqcondB}--\eqref{eqcondU} and then taking the coincidence limit $\varepsilon \to 0$, in accordance with the point-splitting subtraction procedure \cite{Birrell:1982ix}.
Specifically, for the Boulware state, we define the regularized condensate as 
\begin{align}
    \braket{ \rB | \bar{\chi} \chi | \rB }(r_*) &\equiv  
    - \lim_{t' \to t} \frac{1}{2} \, 
    \Tr \braket{\rB | [ \chi(t,r_*), \bar{\chi}(t', r_*) ] | \rB}_{\text{reg}} 
    \notag \\
    &= - \int_0^\infty d\omega \, [ \mathcal{S}^\In_\omega (r_*) + \mathcal{S}^\Up_\omega (r_*) - \mathcal{S}^{\text{(sub)}}_\omega (r_*) ] \,,
    \label{eqcondregB}
\end{align}
where the subscript ``reg'' in the first line indicates that the quantity is regularized by subtracting the short-distance singularity.
Applying the same procedure to the Hartle--Hawking and Unruh states, we obtain
\begin{align}
    \braket{ \rH | \bar{\chi} \chi | \rH }(r_*) 
    &= - \int_0^\infty d\omega \, \{ \tanh (4\pi M \omega ) [\mathcal{S}^\In_\omega (r_*) + \mathcal{S}^\Up_\omega (r_*)] - \mathcal{S}^{\text{(sub)}}_\omega (r_*) \} \,,
    \label{eqcondregH}\\
    \braket{ \rU | \bar{\chi} \chi | \rU }(r_*) 
    &= -\int_0^\infty d\omega \, [ \mathcal{S}^\In_\omega (r_*) + \tanh (4\pi M \omega ) \mathcal{S}^\Up_\omega (r_*) - \mathcal{S}^{\text{(sub)}}_\omega (r_*) ] \,.
    \label{eqcondregU}
\end{align}

The regularized condensates given above are functionals of the effective mass $\tilde{\sigma}(r_*)$ and provide the right-hand side of the self-consistent equation \eqref{eqchisce} in the respective states. 
The equation to be solved can thus be cast into the following form,
\begin{align}
    \frac{\tilde{\sigma}(r_*)}{\lambda} &= \lim_{\Lambda \to \infty} \int_0^\Lambda d\omega \, [ w^\In_\omega \, \mathcal{S}^\In_\omega (r_*) + w^\Up_\omega \, \mathcal{S}^\Up_\omega (r_*) - \mathcal{S}^{\text{(sub)}}_\omega (r_*) ] \,,
    \label{eqSCEint}
\end{align}
where the spectral weights $w^\In_\omega$ and $w^\Up_\omega$ are given by
\begin{align}
    (w^\In_\omega, w^\Up_\omega ) 
    &= 
    \begin{cases}
        (1, 1),    &\text{(Boulware state)} \\
        (\tanh(4\pi M \omega), \tanh(4\pi M \omega)),    &\text{(Hartle--Hawking state)} \\
        (1, \tanh(4\pi M \omega)),    &\text{(Unruh state)} \,.
    \end{cases}
    \label{eqWeight}
\end{align}

\subsection{Self-consistent equation at infinity}
\label{subsec:SCEinInfinity}

In the next section, we will numerically solve the self-consistent equation \eqref{eqSCEint} throughout the black hole exterior to obtain the mass profiles. 
Before that, let us examine the equation in the asymptotic region $r_* \to +\infty$, where the spacetime becomes flat.

We first consider the Boulware state, for which we denote the asymptotic mass by $\sigma_{\rB\infty}$, 
\begin{align}
\sigma_{\rB \infty} \equiv \sigma_\infty\big|_{\text{Boulware state}} \,.
\label{eqsigmaBinf}
\end{align}
Using the asymptotic forms of $\chi^\In_\omega(r_*)$ and $\chi^\Up_\omega(r_*)$ given in Eqs.~\eqref{eqchiin1} and \eqref{eqchiup1}, together with the relation \eqref{eqWronsk3-2}, we obtain the sum of the in- and up-mode contributions as
\begin{align}
    \int_{0}^\Lambda d\omega \, [\cS^\In_\omega (r_*) + \cS^\Up_\omega (r_*)] 
    \xrightarrow{r_* \to + \infty} \frac{\sigma_{\rB\infty}}{\pi} \int_{\sigma_{\rB\infty}}^\Lambda d\omega \, \frac{1}{\sqrt{\omega^2 - \sigma_{\rB\infty}^2}}
    = \frac{\sigma_{\rB\infty}}{\pi} \ln \frac{2\Lambda}{\sigma_{\rB\infty}} + O(\Lambda^{-2}) \,,
    \label{eqcondBinf2}
\end{align}
where the contribution from $\omega < \sigma_{\rB\infty}$ vanishes in the limit $r_* \to +\infty$, since the up modes decay exponentially and the in modes are absent in this frequency range.
The interference term between the incident and reflected waves of the in modes also averages to zero upon integration over $\omega$ due to its increasingly rapid oscillations as $r_* \to +\infty$.
On the other hand, since $f(r) \to 1$ and $\tilde{\sigma}(r_*) \to \sigma_{\rB\infty}$ as $r_* \to +\infty$, the spectral integral of the subtraction term $\mathcal{S}^{\text{(sub)}}_\omega$ reduces to
\begin{align}
     \int_0^\Lambda d\omega \, \cS^{\text{(sub)}}_\omega (r_*) \xrightarrow{r_* \to + \infty} 
     \frac{\sigma_{\rB\infty}}{\pi} \int_0^\Lambda d\omega \, \frac{1}{\sqrt{\omega^2 + \mu^2}} 
     = \frac{\sigma_{\rB\infty}}{\pi} \ln \frac{2\Lambda}{\mu} + O(\Lambda^{-2}) \,.
     \label{eqcondBinf3}
\end{align}
Substituting these results into Eq.~\eqref{eqSCEint} in the limit $r_* \to +\infty$, we obtain the self-consistent equation for $\sigma_{\rB\infty}$,
\begin{align}
    \frac{\sigma_{\rB\infty}}{\lambda} = \frac{\sigma_{\rB\infty}}{\pi} \ln \frac{\mu}{\sigma_{\rB\infty}} \,.
    \label{eqBinf1}
\end{align}
Besides the trivial solution $\sigma_{\rB\infty} = 0$, this equation admits the nontrivial solution
\begin{align}
    \sigma_{\rB\infty} = \mu \, e^{-\pi/\lambda} \,.
    \label{sigma0zerotemp}
\end{align}
Indeed, this is a stable solution of the Gross--Neveu model in flat spacetime at zero temperature \cite{Gross:1974jv}. 
In what follows, we use $\sigma_{\rB\infty}$ as a reference mass scale for comparing the mass profiles in different states.

\begin{figure}[t]
    \centering
    \includegraphics{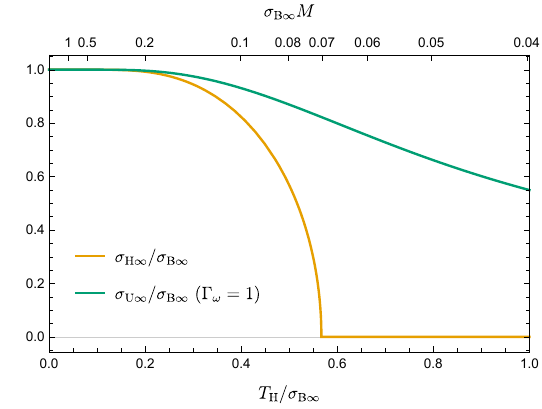}
    \caption{The asymptotic masses $\sigma_{\rH\infty}$ and $\sigma_{\rU\infty}$ in the Hartle--Hawking and Unruh states, respectively, normalized by $\sigma_{\rB\infty}$, are shown as functions of $T_\rH/\sigma_{\rB\infty}$ (bottom axis) or $\sigma_{\rB\infty}M$ (top axis). For the Unruh state, we assume $\Gamma_\omega = 1$ for $\omega > \sigma_{\rU\infty}$.
    }
    \label{fig:massInf}
\end{figure}

For the Hartle--Hawking state, we denote the asymptotic mass by $\sigma_{\rH\infty}$,
\begin{align}
    \sigma_{\rH\infty} \equiv \sigma_\infty\big|_{\text{Hartle--Hawking state}} \,.
    \label{eqsigmaHinf}
\end{align}
In the asymptotic limit $r_* \to +\infty$, the self-consistent equation for the nontrivial solution reduces to
\begin{align}
     \ln \frac{\sigma_{\rH\infty}}{\sigma_{\rB\infty}} + 2 \int_{\sigma_{\rH\infty}}^\infty d\omega \, \frac{1}{\sqrt{\omega^2 - \sigma_{\rH\infty}^2}} \frac{1}{e^{\omega / T_\rH} + 1} &= 0 \,,
     \label{eqHinf2}
\end{align}
with $T_\rH = (8 \pi M)^{-1}$. 
This reproduces the equation for the Gross--Neveu model in flat spacetime at temperature $T_\rH$ \cite{Jacobs:1974ys} and implies that the asymptotic mass  $\sigma_{\rH\infty}$ is suppressed relative to $\sigma_{\rB\infty}$ due to thermal effects.
Using the expansion of the integral for $\sigma_{\rH\infty}/T_\rH \ll 1$ \cite{Dolan:1973qd}
\begin{align}
    \int_{\sigma_{\rH\infty}}^\infty d\omega \, \frac{1}{\sqrt{\omega^2 - \sigma_{\rH\infty}^2}} \frac{1}{e^{\omega / T_\rH} + 1} 
    &= - \frac{\gamma_\rE}{2} - \frac{1}{2} \ln \frac{\sigma_{\rH\infty}}{\pi T_\rH} + O\bigg( \frac{\sigma_{\rH\infty}^2}{T_\rH^2} \bigg) \,,
    \label{eqHinf2-2}
\end{align}
we find that the logarithmic dependence on $\sigma_{\rH\infty}$ cancels in Eq.~\eqref{eqHinf2}.
Taking the limit $\sigma_{\rH\infty} \to 0$, we then obtain the critical temperature $T_\rc = \sigma_{\rB\infty} e^{\gamma_\rE} / \pi \simeq 0.567 \sigma_{\rB\infty}$.
At low temperatures $T_\rH \ll \sigma_{\rB \infty} $, the approximate solution is given by 
\begin{align}
    \frac{\sigma_{\rH\infty}}{\sigma_{\rB\infty}} \simeq 1  - \sqrt{\frac{2\pi T_\rH}{\sigma_{\rB\infty}}} \, e^{- \sigma_{\rB\infty} / T_\rH}
    = 1  - \frac{1}{2\sqrt{\sigma_{\rB\infty} M}} \, e^{- 8 \pi \sigma_{\rB\infty} M} \,. 
    \label{eqHinf3}
\end{align}
The numerical solution to Eq.~\eqref{eqHinf2} is shown in Fig.~\ref{fig:massInf} as a function of $T_\rH / \sigma_{\rB \infty}$ or $\sigma_{\rB \infty} M $.

For the Unruh state, we denote the asymptotic mass by $\sigma_{\rU\infty}$, 
\begin{align}
    \sigma_{\rU\infty} \equiv \sigma_\infty\big|_{\text{Unruh state}} \,.
    \label{eqsigmaUinf}
\end{align}
In this state, only the up-mode spectral function $\mathcal{S}^\Up_\omega (r_*)$ is multiplied by $\tanh (4\pi M \omega)$ in Eq.~\eqref{eqSCEint}.
In the asymptotic limit $r_* \to + \infty$, the self-consistent equation for the nontrivial solution $\sigma_{\rU\infty} > 0$ reduces to
\begin{align}
     \ln \frac{\sigma_{\rU\infty}}{\sigma_{\rB\infty}} + \int_{\sigma_{\rU\infty}}^\infty d\omega \, \frac{1}{\sqrt{\omega^2 - \sigma_{\rU\infty}^2}} \frac{\Gamma_\omega}{e^{\omega / T_\rH} + 1} &= 0 \,,
     \label{eqUinf3}
\end{align}
where $\Gamma_\omega$ is the greybody factor defined in Eq.~\eqref{eqGreybody}.
Since $0 \leq \Gamma_\omega \leq 1$ and $\Gamma_\omega \to 1$ as $\omega \to \infty$, it follows that $\sigma_{\rH\infty} < \sigma_{\rU\infty} < \sigma_{\rB\infty}$.
If we approximate the greybody factor as $\Gamma_\omega = 1$ for $\omega > \sigma_{\rU\infty}$, we find from the expansion \eqref{eqHinf2-2} that the mass behaves as $\sigma_{\rU\infty} \simeq \sigma_{\rB\infty} T_\rc/T_\rH$ for $\sigma_{\rU\infty}/T_\rH \ll 1$.
Remarkably, it cannot vanish continuously at any finite Hawking temperature. 
Under the same assumption, the approximate solution at low temperatures is given by 
\begin{align}
    \frac{\sigma_{\rU\infty}}{\sigma_{\rB\infty}} \simeq 1  - \sqrt{\frac{\pi T_\rH}{2\sigma_{\rB\infty}}} \, e^{- \sigma_{\rB\infty} / T_\rH}
    = 1  - \frac{1}{4\sqrt{\sigma_{\rB\infty} M}} \, e^{- 8 \pi \sigma_{\rB\infty} M} \,. 
    \label{eqUinf4}
\end{align}
The numerical solution to Eq.~\eqref{eqUinf3} obtained under the assumption of $\Gamma_\omega = 1$ for $\omega > \sigma_{\rU\infty}$ is also shown in Fig.~\ref{fig:massInf}.

As discussed above, the asymptotic masses in the Hartle--Hawking and Unruh states are reduced relative to the zero-temperature mass in the Boulware state due to thermal effects.
One might then suspect that a similar result holds at finite radial coordinates if the Hawking temperature $T_\rH$ is replaced by the Tolman temperature $T_\rT \equiv T_\rH /\sqrt{f(r)}$, which is the local temperature measured by a static observer. 
For a black hole with $T_\rH < T_\rc$, there necessarily exists a radius at which the Tolman temperature reaches the critical temperature $T_\rc$, since the Tolman temperature diverges toward the horizon.
If the replacement of the Hawking temperature by the Tolman temperature were valid, the broken symmetry would therefore be restored and the mass would vanish inside that radius in the Hartle--Hawking state.
In the Unruh state, on the other hand, the mass would vanish in the 
near-horizon limit.
However, this argument is too naive, as it assumes that the condensate is determined solely by the local temperature.
Hence, we need to solve the Dirac equation numerically in the presence of a spatially varying mass and determine the mass profile self-consistently, as we do in the next section.

\section{Symmetry breaking profiles}
\label{sec:profiles}

In this section, we numerically solve the self-consistent equation \eqref{eqSCEint} and present the resulting mass profiles $\sigma(r_*)$ characterizing the symmetry breaking.
In our calculations, we fix the renormalization scale to $\mu = e^\pi\,\sigma_{\rB\infty}$, which implies $\lambda = 1$ according to Eq.~\eqref{sigma0zerotemp}.
We normalize the mass profiles by the zero-temperature asymptotic mass $\sigma_{\rB\infty}$ and express the radial coordinate in units of $M$, so that the system is characterized by a single dimensionless parameter $\sigma_{\rB\infty} M$.
For a fixed $\sigma_{\rB\infty}$, smaller values of $\sigma_{\rB\infty} M$ correspond to higher Hawking temperatures.
We consider the regime in which the asymptotic mass in the Hartle--Hawking state is nonvanishing, namely, $T_\rH < T_\rc$, or equivalently, $\sigma_{\rB\infty} M > e^{-\gamma_\rE}/8 \simeq 0.070$, and focus on how the mass profiles vary toward the black hole horizon.

We solve the self-consistent equation \eqref{eqSCEint} 
iteratively:
Starting with a given mass profile $\sigma(r_*)$, we solve the Dirac equation \eqref{eqDirPos} to obtain the mode functions and evaluate the spectral integral on the right-hand side of Eq.~\eqref{eqSCEint}. 
This result provides a new candidate for the mass profile through Eq.~\eqref{eqSCEint}, and we use this updated profile to solve the Dirac equation again and reevaluate the spectral integral.
We repeat this procedure until the mass profile has sufficiently converged. 
For further details of the numerical calculations, see Appendix \ref{app:numerical}.

\begin{figure}[!tb]
    \centering
    \includegraphics{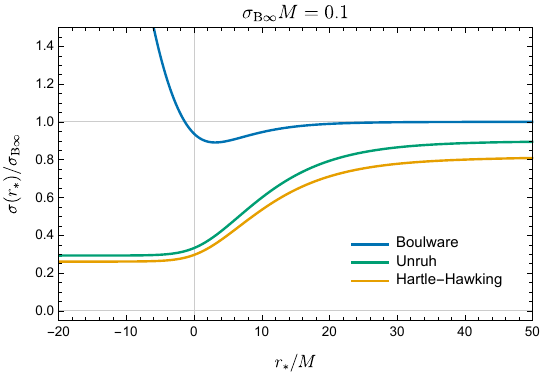}
    \vspace{-5pt}
    \caption{Numerically obtained mass profiles $\sigma(r_*)$ in the Boulware, Unruh, and Hartle--Hawking states for $\sigma_{\rB\infty} M = 0.1$.}
    \label{fig:plotComp}
\end{figure}

The mass profiles $\sigma(r_*)$ obtained for the Boulware, Hartle--Hawking, and Unruh states with $\sigma_{\rB\infty} M = 0.1$ are shown in Fig.~\ref{fig:plotComp}.
In the Hartle--Hawking and Unruh states, the dynamically generated masses are suppressed relative to the zero-temperature asymptotic mass $\sigma_{\rB\infty}$.
The suppression is stronger in the Hartle--Hawking state than in the Unruh state, as expected from the fact that both the in and up sectors are thermal in the former, whereas only the up sector is thermal in the latter.
Remarkably, Fig.~\ref{fig:plotComp} also shows that, in both states, the masses decrease toward the horizon but converge to nonzero values rather than vanishing in the horizon limit $r_* \to - \infty$.
This is contrary to the naive expectation based on the Tolman temperature discussed at the end of the previous section.
In contrast, the mass in the Boulware state appears to diverge as $r_* \to -\infty$, suggesting the singular nature of this state at the horizon.

\begin{figure}[!tb]
    \centering
    \includegraphics[width=0.49\textwidth]{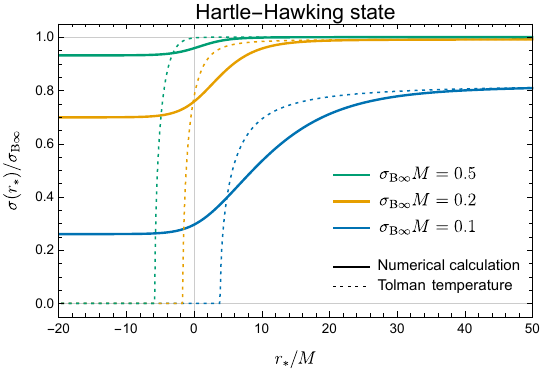}
    \hfill
    \includegraphics[width=0.49\textwidth]{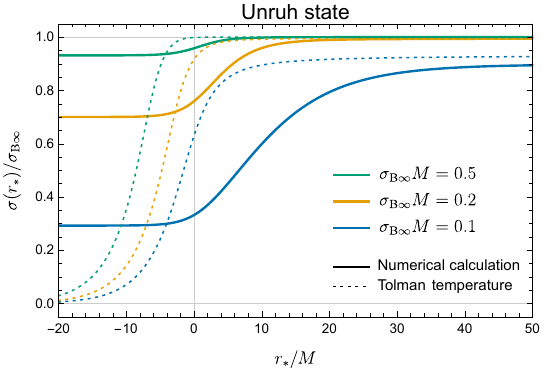}
    \vspace{-5pt}
    \caption{Mass profiles in the Hartle--Hawking (left) and Unruh (right) states for several values of $\sigma_{\rB\infty}M$. The solid curves show the numerical results, while the dotted curves represent the naive predictions with the Tolman temperature applied to the asymptotic self-consistent equations \eqref{eqHinf2} and \eqref{eqUinf3} (assuming $\Gamma_\omega = 1$ for the Unruh state).}
    \label{fig:plotHH-U}
\end{figure}

Figure~\ref{fig:plotHH-U} shows the mass profiles for different values of $\sigma_{\rB\infty} M$ in the Hartle--Hawking and Unruh states.
For smaller values of $\sigma_{\rB\infty} M$, the mass is more strongly suppressed due to the higher Hawking temperature.
In the same figure, the dotted curves represent the naive predictions obtained by replacing the Hawking temperature $T_\rH$ in the asymptotic self-consistent equations \eqref{eqHinf2} and \eqref{eqUinf3} with the Tolman temperature $T_\rT = T_\rH / \sqrt{f(r)}$, assuming $\Gamma_\omega = 1$ for $\omega > \sigma_{\rU\infty}$ in the Unruh state.
While the numerical results approach these predictions at large radius, they differ significantly toward the horizon, where the naive predictions yield vanishing masses.
These results demonstrate a breakdown of the naive assumption that the condensate is determined solely by the local Tolman temperature.

\begin{figure}[!tb]
    \centering
    \includegraphics{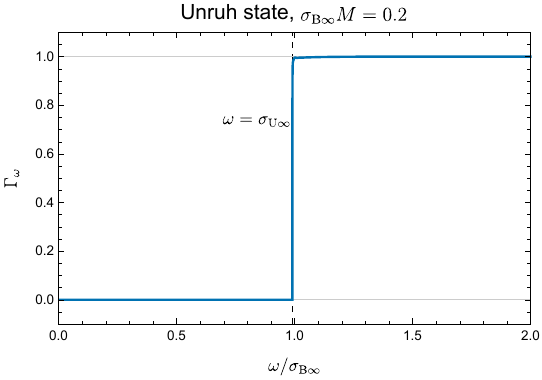}
    \vspace{-5pt}
    \caption{Greybody factor $\Gamma_\omega$ in the Unruh state for $\sigma_{\rB\infty}M = 0.2$.
    The vertical dashed line represents the threshold $\omega = \sigma_{\rU\infty}$, with $\sigma_{\rU\infty}$ estimated from the mass profile.}
    \label{fig:plotGammaU}
\end{figure}

We also show in Fig.~\ref{fig:plotGammaU} an example of the greybody factor $\Gamma_\omega$ in the Unruh state, read off from the up-mode functions $\chi^\Up_\omega(r_*)$ constructed using the obtained mass profile.
We see that the approximation $\Gamma_\omega \simeq 1$ is valid for $\omega > \sigma_{\rU\infty}$, where $\sigma_{\rU\infty}$ is estimated from the numerical mass profile.
The same qualitative behavior holds in the Hartle--Hawking state.
This behavior of $\Gamma_\omega$ can be intuitively understood from the fact that the mass $\sigma(r_*)$ monotonically increases with $r_*$, so that in two dimensions, there is no classical potential barrier for up modes with $\omega > \sigma_\infty$.

\begin{figure}[!tb]
    \centering
    \includegraphics[width=\textwidth]{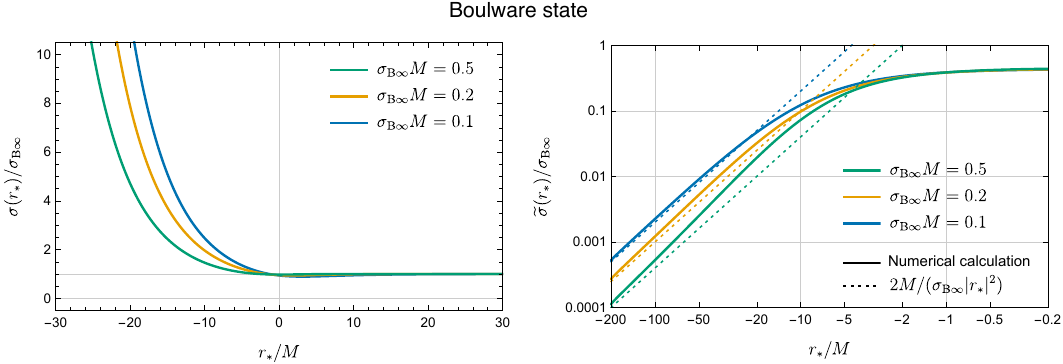}
    \vspace{-10pt}
    \caption{Physical mass $\sigma(r_*)$ (left) and effective mass $\tilde{\sigma}(r_*)$ (right) in the Boulware state for several values of $\sigma_{\rB\infty}M$. 
    In the right panel, the dotted lines represent $2M/(\sigma_{\rB\infty}|r_*|^2)$.}
    \label{fig:plotB}
\end{figure}

Finally, the left and right panels of Fig.~\ref{fig:plotB} show the physical mass $\sigma(r_*)$ and the effective mass $\tilde{\sigma}(r_*) = \sqrt{f(r)}\,\sigma(r_*)$, respectively, in the Boulware state for several values of $\sigma_{\rB\infty}M$.
The physical mass $\sigma(r_*)$ exhibits divergent behavior toward the horizon $r_* \to -\infty$.
Nevertheless, the effective mass $\tilde{\sigma}(r_*)$ vanishes in this limit, and thus our initial assumption \eqref{eqsigmaasy} still holds.
Furthermore, the right panel suggests that the effective mass approaches the asymptotic form $\tilde{\sigma}(r_*) \simeq 2M/|r_*|^2$. 
In the next section, we investigate this near-horizon behavior analytically.

\section{Analytical considerations on the horizon limit}
\label{sec:analytic}

Numerical calculations in the previous section show that the dynamically generated mass $\sigma(r_*)$, or equivalently the condensate $\braket{\bar{\psi}\psi}$, approaches nonzero values in the Hartle--Hawking and Unruh states toward the horizon $r_* \to -\infty$, whereas it diverges in the Boulware state.
In this section, we aim to gain an analytical understanding of this near-horizon behavior.

\subsection{General discussion}
\label{subsec:GeneralDiscussion}

To assess the validity of the local temperature approximation, we first consider the thermally populated modes, namely, both the in and up modes in the Hartle--Hawking state and only the up modes in the Unruh state.
A simple criterion for the local temperature approximation is that the Tolman temperature should vary little over the thermal length scale.
To quantify this condition, we define
\begin{equation}
    L_{\mathrm{th}} \equiv \frac{1}{T_\rT} \,,
    \qquad
    L_\rT \equiv \left|\frac{d\ln T_\rT}{d\ell}\right|^{-1} \,,
    \label{eqTolmanLengths}
\end{equation}
where $\ell$ is the proper distance from the horizon along a constant-$t$ surface, with $d\ell = dr/\sqrt{f(r)}$.
Here, $L_{\mathrm{th}}$ is of the order of the typical wavelength of thermally populated fermions in the ultrarelativistic limit, and $L_\rT$ is the characteristic length scale over which the Tolman temperature varies.
The above criterion is then expressed as $L_{\mathrm{th}} \ll L_\rT$.
However, we find
\begin{equation}
    \frac{L_{\mathrm{th}}}{L_\rT}
    = \frac{f'(r)}{2T_\rH}
    = 8\pi\left(\frac{M}{r}\right)^2
    \xrightarrow{r \to 2M} 2\pi \,.
    \label{eqTolmanScale}
\end{equation}
Thus, the separation of scales required for the local temperature approximation is lost near the horizon.
As seen in Fig.~\ref{fig:plotHH-U}, appreciable deviations from the local temperature approximation also occur away from the horizon.
These deviations may be partly attributed to the growth of the correlation length near the critical temperature in homogeneous thermal equilibrium and to wave reflection.

We now examine the behavior of the condensate near the horizon in more detail.
Let us note that the spectral integral of the subtraction term $\mathcal{S}^{\text{(sub)}}_\omega (r_*)$ in Eq.~\eqref{eqdiv3} is given by
\begin{align}
    \int_0^\Lambda d\omega \, \mathcal{S}^{\text{(sub)}}_\omega (r_*)
    &= \frac{\tilde{\sigma}(r_*)}{\pi} \, \text{arcsinh} \bigg( \frac{\Lambda}{\sqrt{f(r)} \, \mu} \bigg)
    = \frac{\tilde{\sigma}(r_*)}{\pi} \, \ln \frac{2\Lambda}{\sqrt{f(r)} \, \mu} + O(\Lambda^{-2}) 
    \notag \\
    &\quad \xrightarrow{r_* \to -\infty} 
    \frac{\tilde{\sigma}(r_*)}{\pi} 
    \bigg( \ln \frac{2\Lambda}{\mu} - \kappa r_* + \frac{1}{2} \bigg)
    + O(\Lambda^{-2}) \,,
    \label{eqana1}
\end{align}
where we have used $f(r) \simeq e^{r_* / (2M) -1}$ as $r_* \to - \infty$ and introduced 
\begin{align}
    \kappa \equiv \frac{1}{4M} \,. 
    \label{eqdefkappa}
\end{align}
In Eq.~\eqref{eqana1}, the term $-\kappa r_*$ in the parentheses diverges in the horizon limit $r_* \to -\infty$.
For the condensate $\braket{\bar{\psi}\psi}$ to remain finite in this limit, this divergent term must be canceled by contributions from the weighted spectral integrals of $\mathcal{S}^\In_\omega (r_*)$ and $\mathcal{S}^\Up_\omega (r_*)$.
As we will see below, this cancellation occurs in the Hartle--Hawking and Unruh states owing to the thermal weight $\tanh (4\pi M \omega)$.

Since the effective mass $\tilde{\sigma} (r_*)$ is assumed to vanish as $r_* \to -\infty$, Eq.~\eqref{eqchihor} gives the leading-order solution near the horizon.
However, noting that the subtraction term in Eq.~\eqref{eqana1} is proportional to $\tilde{\sigma}(r_*)$, we should also take into account corrections to the mode functions $\chi^a_\omega(r_*)$ $(a=\In, \Up)$ due to the small effective mass.
To this end, we write
\begin{align}
    \chi^a_\omega(r_*) = 
    \begin{pmatrix}
        \chi^{a +}_\omega(r_*) \\
        \chi^{a -}_\omega(r_*)
    \end{pmatrix}
    =
    \mathcal{N}^a_\omega 
    \begin{pmatrix}
        A^a_\omega e^{i \omega r_*} + \delta \chi^{a+}_\omega (r_*) \\
        B^a_\omega e^{-i \omega r_*} + \delta \chi^{a-}_\omega (r_*) 
    \end{pmatrix} \,,
    \label{eqana2}
\end{align}
where $A^\In_\omega = 0$ and $A^\Up_\omega = 1$ by the definitions of the modes \eqref{eqchiin1}--\eqref{eqchiup2}.
The corrections $\delta \chi^{a+}_\omega (r_*)$ and $\delta \chi^{a-}_\omega (r_*)$ can be obtained by solving the Dirac equation \eqref{eqDirPos} perturbatively. 
At first order in the effective mass, we have
\begin{align}
    \delta \chi^{a+}_\omega (r_*) &\simeq
    -i B^a_\omega \, e^{i\omega r_*} \int_{-\infty}^{r_*} dr_*' \, \tilde{\sigma}(r_*') \, e^{-2i\omega r_*'} 
    \,,
    \label{eqana5}\\
    \delta \chi^{a-}_\omega (r_*) &\simeq
    i A^a_\omega \, e^{-i\omega r_*} \int_{-\infty}^{r_*} dr_*' \, \tilde{\sigma}(r_*') \, e^{2i\omega r_*'} \,.
    \label{eqana6}
\end{align}
The spectral functions $\mathcal{S}^a_\omega(r_*)$ defined in Eqs.~\eqref{defSin} and \eqref{defSup} then take the following forms,
\begin{align}
    \mathcal{S}^\In_\omega(r_*)
    &\simeq \frac{1}{2\pi} \bigg( 1 + \frac{\omega}{k} \bigg) |B^\In_\omega|^2 \, \text{Re} \bigg[ i \, e^{-2i \omega r_*} \int_{-\infty}^{r_*} dr_*' \, \tilde{\sigma}(r_*') \, e^{2i\omega r_*'} \bigg] \, \theta(\omega - \sigma_\infty) \,,
    \label{eqana7}\\
    \mathcal{S}^\Up_\omega(r_*) 
    &\simeq \frac{1}{\pi} \, \text{Re} [ B^\Up_\omega e^{-2i\omega r_*} ] 
    + \frac{1}{\pi} (1 + |B^\Up_\omega|^2) 
    \, \text{Re} \bigg[ i \, e^{-2i \omega r_*} \int_{-\infty}^{r_*} dr_*' \, \tilde{\sigma}(r_*') \, e^{2i\omega r_*'} \bigg] \,,
    \label{eqana8}
\end{align}
where we have used Eq.~\eqref{eqnorm}.
Using Eq.~\eqref{eqWronsk3-3} for $\omega > \sigma_\infty$ and Eq.~\eqref{eqWronsk4} for $\omega < \sigma_\infty$, we can simplify the sum of $\mathcal{S}^\In_\omega (r_*)$ and $\mathcal{S}^\Up_\omega (r_*)$ as
\begin{align}
    \mathcal{S}^\In_\omega (r_*) + \mathcal{S}^\Up_\omega (r_*)
    &\simeq \frac{1}{\pi} \, \text{Re} [ B^\Up_\omega e^{-2i\omega r_*} ] 
    + \frac{2}{\pi} \, \text{Re} \bigg[ i \, e^{-2i\omega r_*} \int_{-\infty}^{r_*} dr_*' \, \tilde{\sigma}(r_*') \, e^{2i\omega r_*'} \bigg] 
    \notag \\
    &= \mathcal{S}^{\text{(0)}}_\omega (r_*) + \mathcal{S}^{\text{(1)}}_\omega (r_*) \,,
    \label{eqana9}
\end{align}
which holds both for $\omega > \sigma_\infty$ and for $\omega < \sigma_\infty$.
Here, we have defined 
\begin{align}
    \mathcal{S}^{\text{(0)}}_\omega (r_*)
    &\equiv \frac{1}{\pi} \, \text{Re}[ B^\Up_\omega e^{-2i \omega r_*} ] \,,
    \label{eqana9-2}\\
    \mathcal{S}^{\text{(1)}}_\omega (r_*)
    &\equiv \frac{2}{\pi} \, \text{Re} \bigg[ i \, e^{-2i\omega r_*} \int_{-\infty}^{r_*} dr_*' \, \tilde{\sigma}(r_*') \, e^{2i\omega r_*'} \bigg] \,.
    \label{eqana9-3}
\end{align}
The term $\mathcal{S}^{\text{(0)}}_\omega (r_*)$ represents the interference between the incident and reflected waves of the up mode, whereas $\mathcal{S}^{\text{(1)}}_\omega (r_*)$ arises from the mixing of the spinor components induced by the nonzero effective mass $\tilde{\sigma}(r_*)$.

\subsection{Hartle--Hawking state}
\label{subsec:AnalyticHH}

Let us assume that the physical mass $\sigma (r_*)$ converges to a finite value $\sigma_\rh$ as $r_* \to - \infty$ and investigate how $\sigma_\rh$ is determined in the Hartle--Hawking state.
Since $f(r) \simeq e^{2\kappa r_* -1}$ as $r_* \to -\infty$, the effective mass $\tilde{\sigma}(r_*) = \sqrt{f(r)} \, \sigma(r_*)$ asymptotically behaves as 
\begin{align}
    \tilde{\sigma}(r_*) \simeq s_\rh \, e^{\kappa r_*} \,, 
    \qquad 
    s_\rh \equiv e^{-1/2} \sigma_\rh \,.
    \label{eqana11}
\end{align}
Using Eq.~\eqref{eqana9}, the condensate in the Hartle--Hawking state \eqref{eqcondregH} can be expressed near the horizon as
\begin{align}
    \braket{\rH | \bar{\chi} \chi | \rH} (r_*) 
    &\simeq - \lim_{\Lambda \to \infty} \int_0^\Lambda d\omega \, \bigg\{
    \tanh\bigg( \frac{\pi \omega}{\kappa} \bigg) [ \mathcal{S}^{(0)}_\omega (r_*) + \mathcal{S}^{(1)}_\omega (r_*) ]
    - \mathcal{S}^{\text{(sub)}}_\omega (r_*) 
    \bigg\}\,.
    \label{eqana18-2}
\end{align}
Substituting the asymptotic form \eqref{eqana11} into Eq.~\eqref{eqana9-3}, we obtain  
\begin{align}
    \mathcal{S}^{(1)}_\omega (r_*)
    &\simeq \frac{2\tilde{\sigma}(r_*) }{\pi}  \frac{2\omega}{\kappa^2 + 4\omega^2} \,.
    \label{eqana11-2}
\end{align}
The weighted integral of $\mathcal{S}^{(1)}_\omega (r_*)$ then reads 
\begin{align}
    \int_0^\Lambda d\omega \, 
    \tanh \bigg( \frac{\pi\omega}{\kappa} \bigg) \, \mathcal{S}^{(1)}_\omega (r_*)
    &\simeq \frac{2\tilde{\sigma}(r_*)}{\pi} 
    \int_0^\Lambda d\omega \, \bigg( 1 - \frac{2}{e^{2\pi\omega / \kappa} + 1} \bigg) \frac{2\omega}{\kappa^2 + 4 \omega^2} 
    \notag \\
    &= \frac{2\tilde{\sigma}(r_*)}{\pi} 
    \bigg( \frac{1}{2} \ln \frac{2\Lambda}{\kappa} + O(\Lambda^{-2}) - \int_0^\Lambda d\omega \, \frac{2}{e^{2\pi\omega / \kappa} + 1} \frac{2\omega}{\kappa^2 + 4 \omega^2} \bigg) \,.
    \label{eqana19}
\end{align}
The integral in the second line converges as $\Lambda \to \infty$.
Subtracting Eq.~\eqref{eqana1} from Eq.~\eqref{eqana19} and taking the limit $\Lambda \to \infty$, we obtain\footnote{
The integral in the second line of Eq.~\eqref{eqana20} can be evaluated using the identity
\begin{align}
    \frac{1}{e^{2\pi\omega / \kappa} + 1}
    &= \frac{1}{e^{2\pi\omega / \kappa} - 1} - \frac{2}{e^{4\pi\omega / \kappa} - 1} 
    \label{eqana21}
\end{align}
and the formula for the digamma function $\psi(z)$, 
\begin{align}
    \psi(z) &= \ln z - \frac{1}{2z} - 2 \int_0^\infty dt \, \frac{1}{e^{2\pi t} - 1} \frac{t}{z^2 + t^2} \,, 
    \label{eqana22}
\end{align}
together with $\psi (1) = - \gamma_\rE$ and $\psi(1/2) = - \gamma_\rE - 2 \ln 2$.
}
\begin{align}
    &\lim_{\Lambda \to \infty} \int_0^\Lambda d\omega \, \bigg[ \tanh \bigg( \frac{\pi\omega}{\kappa} \bigg) \, \mathcal{S}^{(1)}_\omega (r_*) - \mathcal{S}^{\text{(sub)}}_\omega (r_*) \bigg]
    \notag \\
    &\simeq \frac{\tilde{\sigma}(r_*)}{\pi} 
    \bigg( \ln \frac{\mu}{\kappa} + \kappa r_* - \frac{1}{2} - 2  \int_0^\infty d\omega \, \frac{2}{e^{2\pi\omega / \kappa} + 1} \frac{2\omega}{\kappa^2 + 4 \omega^2} \bigg)
    = \frac{\tilde{\sigma}(r_*)}{\pi} 
    \bigg( \ln \frac{\mu}{2\kappa} + \gamma_\rE + \kappa r_* - \frac{1}{2} \bigg) \,.
    \label{eqana20}
\end{align}
We have thus confirmed that the short-distance (ultraviolet) divergence is properly removed, while the term $\kappa r_*$ that diverges in the horizon limit has yet to be canceled.

The remaining contribution comes from the weighted integral of $\mathcal{S}^{(0)}_\omega (r_*)$, which depends on the reflection coefficient $B^\Up_\omega$. 
To examine the properties of $B^\Up_\omega$, we focus on the spinor component $\chi^{\Up -}_\omega (r_*)$ in Eq.~\eqref{eqana2}, which, under the assumption \eqref{eqana11}, is given by
\begin{align}
    \chi^{\Up -}_\omega (r_*) \simeq \mathcal{N}^\Up_\omega \bigg( B^\Up_\omega \, e^{-i \omega r_*} + i \,
    \frac{s_\rh}{\kappa + 2i\omega} e^{(\kappa + i\omega) r_*} 
    \bigg) \,.
    \label{eqana31}
\end{align}
Importantly, the perturbative correction in this expression becomes singular at the purely imaginary frequency
\begin{align}
    \omega_* \equiv \frac{i\, \kappa}{2} \,.
    \label{eqana32}
\end{align}
Let us consider the up-mode solution at $\omega = \omega_*$ in detail.
Using the near-horizon behavior $\tilde{\sigma}(r_*) \simeq s_\rh e^{\kappa r_*}$ and setting $\omega = \omega_*$ in the Dirac equation \eqref{eqDirPos}, we have
\begin{align}
    i \, \frac{d}{dr_*}
    \begin{pmatrix}
            \chi^{\Up +}_{\omega_*} (r_*)\\
            \chi^{\Up -}_{\omega_*} (r_*)
    \end{pmatrix}
    &= 
    \begin{pmatrix}
        -i \, \kappa / 2    &s_\rh \, e^{\kappa r_*} \\
        - s_\rh \, e^{\kappa r_*}   &i \, \kappa / 2 
    \end{pmatrix}
    \begin{pmatrix}
            \chi^{\Up +}_{\omega_*} (r_*)\\
            \chi^{\Up -}_{\omega_*} (r_*)
    \end{pmatrix}\,.
    \label{eqana33}
\end{align}
As $r_* \to - \infty$, the up-mode solution satisfies the boundary condition
\begin{align}
    \chi^{\Up +}_{\omega_*} (r_*) \simeq \mathcal{N}^\Up_{\omega_*} e^{-\kappa r_*/2} \,,
    \label{eqana34}
\end{align}
which is the leading-order solution to the first row of Eq.~\eqref{eqana33}. 
Substituting this into the second row of Eq.~\eqref{eqana33} and integrating, we obtain a resonant solution
\begin{align}
    \chi^{\Up -}_{\omega_*}(r_*) \simeq i \, \mathcal{N}^\Up_{\omega_*} \, e^{\kappa r_*/ 2} (s_\rh r_* + \mathcal{R}_*) \,,
    \label{eqana35}
\end{align}
where $\mathcal{R}_*$ is an integration constant.
Since the solution $\chi^{\Up -}_{\omega}(r_*)$ itself is regular at $\omega = \omega_*$, the apparent singularity arising from the perturbative correction in Eq.~\eqref{eqana31} must be canceled by a pole in the reflection coefficient $B^\Up_\omega$. 
This implies that the Laurent expansion of $B^\Up_\omega$ around $\omega = \omega_*$ takes the form
\begin{align}
    B^\Up_\omega = - \frac{s_\rh}{2(\omega - \omega_*)} + i \, \mathcal{R}_* + O(\omega -\omega_*) \,.
    \label{eqana36}
\end{align}
Indeed, substituting this form into Eq.~\eqref{eqana31} and taking the limit $\omega \to \omega_*$, we recover the resonant solution \eqref{eqana35}.

\begin{figure}[t]
    \centering
    \includegraphics[width=0.5\textwidth]{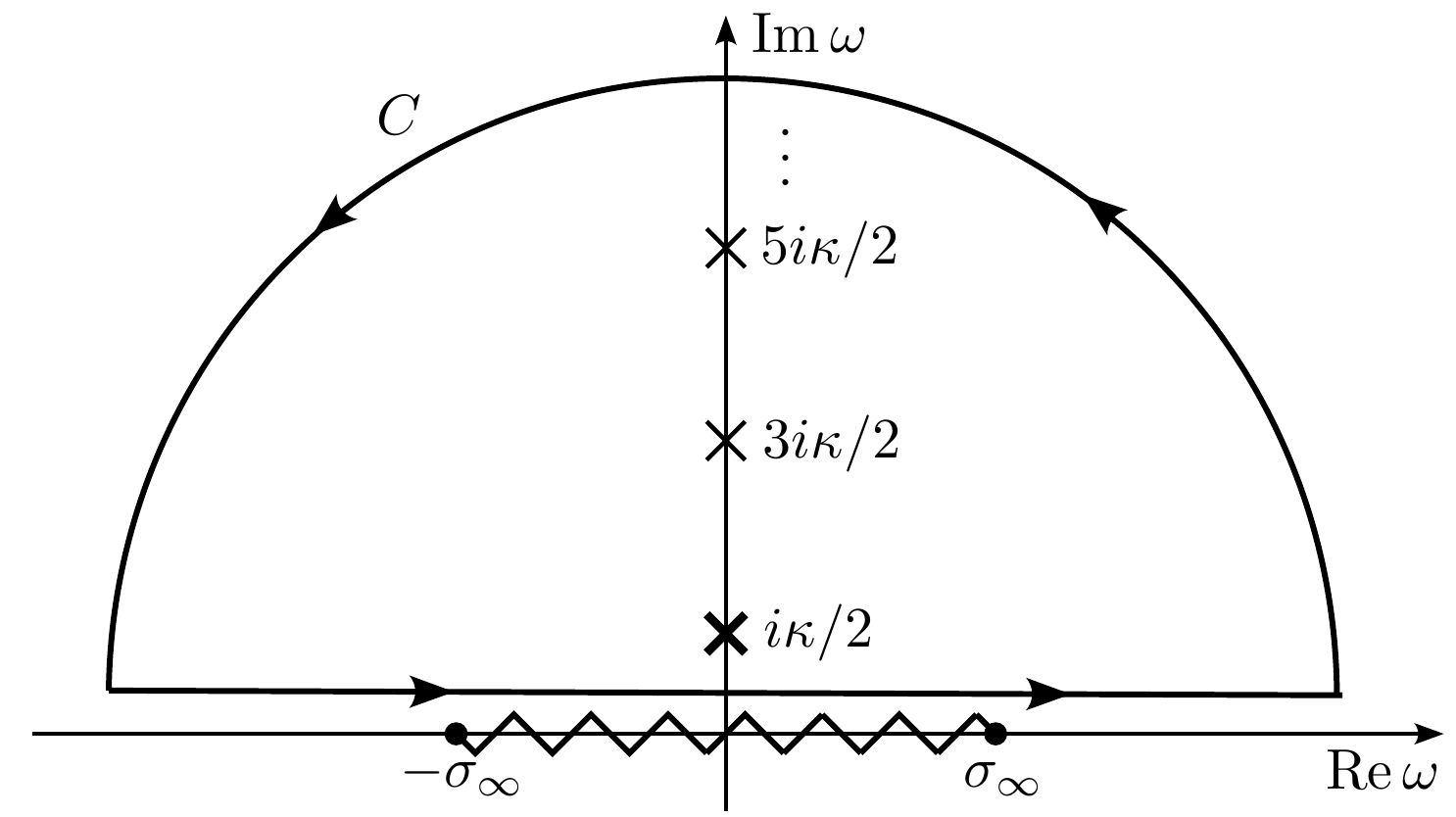}
    \caption{Integration contour $C$ in the complex $\omega$-plane. 
    The poles at $\omega = (2n+1) i \kappa/2$, with integers $n$, lie on the imaginary axis, and $\omega_* = i\kappa/2$ is the leading pole.
    }
    \label{fig:omegaplane}
\end{figure}

This pole structure motivates us to evaluate the weighted integral of $\mathcal{S}^{(0)}_\omega (r_*)$ in the complex $\omega$-plane.
By analytically continuing the Dirac equation \eqref{eqDirPos}, together with the boundary conditions \eqref{eqchiup1} and \eqref{eqchiup2}, to complex $\omega$, we find that $\chi^\Up_{-\omega^*}(r_*) = \sigma_3 \chi^{\Up *}_\omega (r_*)$ and $B^{\Up}_{-\omega^*} = -B^{\Up *}_\omega$ under the convention $\mathcal{N}^{\Up}_{-\omega^*} = \mathcal{N}^{\Up *}_\omega$.\footnote{
The definition of $k$ in Eq.~\eqref{defk} is extended to complex $\omega$ as $k(\omega) = \sqrt{\omega + \sigma_\infty} \sqrt{\omega - \sigma_\infty}$, where each square root takes its principal value. 
With this definition, we have $k(\omega)^* = - k (- \omega^*)$.
The definition of $\rho$ in Eq.~\eqref{defrho} for real $\omega$ can be understood as $\rho(\omega) = -ik(\omega + i 0^+)$.
}
The weighted integral of $\mathcal{S}^{(0)}_\omega (r_*)$ in Eq.~\eqref{eqana18-2} can thus be rewritten as an integral along the entire real axis,
\begin{align}
    \int_0^\infty d\omega \, \tanh \bigg( \frac{\pi \omega}{\kappa} \bigg) \, \mathcal{S}^{(0)}_\omega (r_*) 
    &= \frac{1}{\pi} \int_0^\infty d\omega \, \tanh \bigg( \frac{\pi \omega}{\kappa} \bigg) \, \text{Re}[ B^\Up_\omega e^{-2i\omega r_*} ]
    \notag \\
    &= \frac{1}{2\pi} \int_{-\infty}^\infty d\omega \, \tanh \bigg( \frac{\pi \omega}{\kappa} \bigg) \,  B^\Up_\omega e^{-2i\omega r_*} \,.
    \label{eqana37}
\end{align}
Furthermore, for sufficiently large negative values of $r_*$, the integrand is expected to decay rapidly at large $|\omega|$ in the upper half of the complex $\omega$-plane, allowing us to close the integration contour as
\begin{align}
    \int_0^\infty d\omega \, \tanh \bigg( \frac{\pi \omega}{\kappa} \bigg) \, \mathcal{S}^{(0)}_\omega (r_*) 
    &= \frac{1}{2\pi} \oint_C d\omega \, \tanh \bigg( \frac{\pi \omega}{\kappa} \bigg) \,  B^\Up_\omega e^{-2i\omega r_*} \,,
    \label{eqana38}
\end{align}
where the contour $C$ is shown in Fig.~\ref{fig:omegaplane}.
We can then evaluate the integral by taking the residues.
The factor $\tanh (\pi \omega / \kappa)$ has a series of poles at $\omega = (2n+1) i\kappa /2$ with integers $n$, known as fermionic Matsubara frequencies. 
We focus only on the leading pole $\omega_* = i\kappa /2$ closest to the real axis in the upper half-plane, since the contributions from other poles are exponentially suppressed by the factor $e^{-2i \omega r_*}$.
We note that $B^\Up_\omega$ also has a pole at $\omega = \omega_*$ as shown in Eq.~\eqref{eqana36}, rendering $\omega_*$ a double pole of the integrand in Eq.~\eqref{eqana38}.\footnote{
The poles of the reflection coefficients at the Matsubara frequencies have also been discussed in the context of black hole perturbation theory~\cite{Arnaudo:2025uos,Motohashi:2026mbn,Motohashi:2026tmy,Motohashi:2026ktx}.
}
The Laurent expansion around this pole reads
\begin{align}
    \tanh \bigg( \frac{\pi \omega}{\kappa} \bigg) \,  B^\Up_\omega e^{-2i\omega r_*}
    &= \frac{i \kappa}{\pi} e^{\kappa r_*} \bigg[ \frac{i s_\rh}{2(\omega - \omega_*)^2} + \frac{s_\rh r_* + \mathcal{R}_*}{\omega - \omega_*} + O((\omega - \omega_*)^0) \bigg] \,.
    \label{eqana39}
\end{align}
Thus, assuming that any other singularities of $B^\Up_\omega$ in the upper half-plane satisfy $\mathrm{Im}\,\omega > \kappa/2$, the contour integral \eqref{eqana38} can be evaluated as 
\begin{align}
    \frac{1}{2\pi} \oint_C d\omega \, \tanh \bigg( \frac{\pi \omega}{\kappa} \bigg) \,  B^\Up_\omega e^{-2i\omega r_*} 
    &\simeq 
    - \frac{\kappa}{\pi} e^{\kappa r_*} (s_\rh r_* + \mathcal{R}_*) 
    \simeq - \frac{\kappa}{\pi} \tilde{\sigma}(r_*) \bigg( r_* + \frac{\mathcal{R}_*}{s_\rh} \bigg) \,.
    \label{eqana40}
\end{align}
Combining this with Eq.~\eqref{eqana20}, we finally obtain the near-horizon condensate in the Hartle--Hawking state \eqref{eqana18-2} as
\begin{align}
    \braket{\rH | \bar{\chi} \chi | \rH} (r_*) 
    &\simeq - \frac{\tilde{\sigma}(r_*)}{\pi} \bigg( \ln \frac{\mu}{2\kappa} + \gamma_\rE - \frac{1}{2} - \frac{\kappa \, \mathcal{R}_*}{s_\rh} \bigg) \,.
    \label{eqana41}
\end{align}
Notice that the $\kappa r_*$ part of the subtraction term in Eq.~\eqref{eqana1} is now canceled by the residue at the leading Matsubara pole $\omega_* = i \kappa / 2$.
The presence of a common pole at $\omega = \omega_*$ in both the reflection coefficient $B^\Up_\omega$ and the thermal weight $\tanh(\pi \omega / \kappa)$ is essential for this cancellation.

Substituting Eq.~\eqref{eqana41} into Eq.~\eqref{eqchisce} and dividing both sides by $\tilde{\sigma}(r_*)$ yields the self-consistent equation in the horizon limit,
\begin{align}
    \frac{1}{\lambda} = \frac{1}{\pi} \bigg( \ln \frac{\mu}{2\kappa} + \gamma_\rE - \frac{1}{2} - \frac{\kappa \, \mathcal{R}_*}{s_\rh} \bigg) \,.
    \label{eqana51}
\end{align}
Solving this equation for $s_\rh$ and recalling Eqs.~\eqref{sigma0zerotemp} and \eqref{eqana11}, we obtain the expression for the horizon-limit mass $\sigma_\rh$ as
\begin{align}
    \frac{\sigma_\rh}{\sigma_{\rB \infty}} = \frac{\mathcal{R}_*}{\mathcal{F}(\sigma_{\rB \infty}M)} \,,
    \label{eqana52}
\end{align}
where the function $\mathcal{F}(\sigma_{\rB \infty}M)$ is defined by\footnote{
Equation~\eqref{eqana52} holds except at $\sigma_{\rB\infty} M = e^{1/2-\gamma_\rE}/2 \simeq 0.463$, where $\mathcal{F}(\sigma_{\rB \infty}M)$ vanishes and the self-consistent equation implies $\mathcal{R}_* = 0$.
}
\begin{align}
    \mathcal{F}(\sigma_{\rB \infty}M) \equiv 4 \, e^{-1/2} \sigma_{\rB \infty}M\, \bigg[ \ln (2\sigma_{\rB \infty}M) + \gamma_\rE - \frac{1}{2} \bigg]\,.
    \label{eqana52-2}
\end{align}
Note that Eq.~\eqref{eqana52} is not a closed equation in terms of only local quantities near the horizon, since the constant $\mathcal{R}_*$ is determined by the mass profile $\sigma (r_*)$ throughout the black hole exterior.
Rather, we can use Eq.~\eqref{eqana52} to check the consistency of the mass profiles obtained in Sec.~\ref{sec:profiles}.
\begin{figure}[!t]
    \centering
    \includegraphics[width=\textwidth]{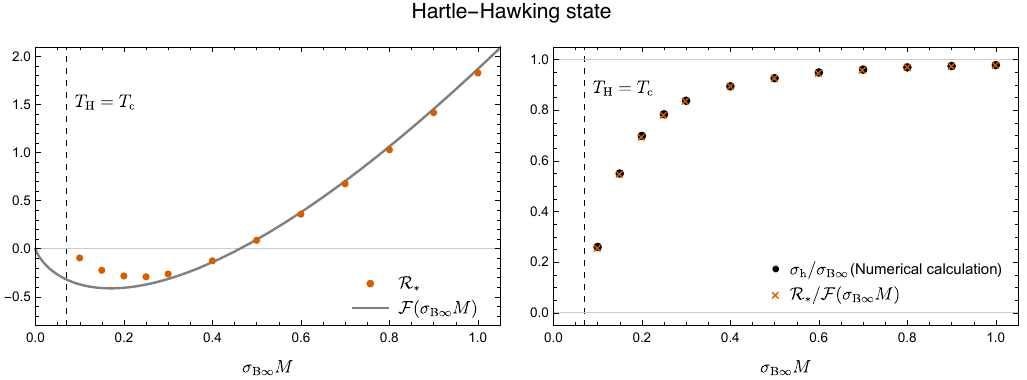}
    \caption{Consistency check of the numerical mass profiles in the Hartle--Hawking state.
    Left: $\mathcal{R}_*$ and the function $\mathcal{F}(\sigma_{\rB\infty} M)$.
    Right: Comparison between $\sigma_\rh/\sigma_{\rB\infty}$ estimated from the 
    mass profiles and $\mathcal{R}_*/\mathcal{F}(\sigma_{\rB\infty} M)$. 
    The vertical dashed lines indicate the critical temperature $T_\rH = T_\rc$.
    }
    \label{fig:plotCheckHH}
\end{figure}
We solve the Dirac equation \eqref{eqDirPos} at $\omega = \omega_*$ with the numerically obtained mass profile $\sigma(r_*)$ to obtain the up-mode solution $(\chi^{\Up +}_{\omega_*}, \chi^{\Up -}_{\omega_*})$.
Based on the asymptotic behavior given in Eqs.~\eqref{eqana34} and \eqref{eqana35}, we then evaluate the constant $\mathcal{R}_*$ as
\begin{align}
    \mathcal{R}_* = \lim_{r_* \to - \infty} \bigg[ -i \, e^{-\kappa r_*} \frac{\chi^{\Up -}_{\omega_*}(r_*)}{\chi^{\Up +}_{\omega_*}(r_*)} - s_\rh r_* \bigg] \,. 
    \label{eqana53}
\end{align}
In the left panel of Fig.~\ref{fig:plotCheckHH}, we show $\mathcal{R}_*$ for various values of $\sigma_{\rB\infty} M$, together with the function $\mathcal{F}(\sigma_{\rB\infty} M)$.
In the right panel, we compare the ratio $\mathcal{R}_*/\mathcal{F}(\sigma_{\rB\infty} M)$ with $\sigma_{\rh}/\sigma_{\rB\infty}$ obtained directly from the numerical mass profiles.
The figure shows that the equality \eqref{eqana52} is well satisfied, indicating the consistency of the mass profiles.
Equation \eqref{eqana52} manifests the fact that the horizon-limit mass $\sigma_\rh$ is not determined solely by local quantities near the horizon but incorporates nonlocal information about the mass profile through $\mathcal{R}_*$.

\subsection{Unruh state}
\label{subsec:AnalyticUnruh}

We next consider the Unruh state.
Using Eq.~\eqref{eqana9}, the condensate \eqref{eqcondregU} can be expressed near the horizon as
\begin{align}
    \braket{\rU | \bar{\chi} \chi | \rU} (r_*) 
    &\simeq - \lim_{\Lambda \to \infty} \int_0^\Lambda d\omega \, \bigg\{
    \tanh \bigg( \frac{\pi \omega}{\kappa}  \bigg) [ \mathcal{S}^{(0)}_\omega (r_*) + \mathcal{S}^{(1)}_\omega (r_*) ] 
    \notag\\
    &\hspace{6em} + \frac{2}{1 + e^{2\pi\omega/\kappa}} \mathcal{S}^{\In}_\omega (r_*) - \mathcal{S}^{\text{(sub)}}_\omega (r_*) 
    \bigg\} \,.
    \label{eqana71}
\end{align}
As in the Hartle--Hawking state, we assume that the asymptotic behavior of the effective mass takes the form \eqref{eqana11}. 
Under this assumption, Eq.~\eqref{eqana7} for $\mathcal{S}^\In_\omega (r_*)$ becomes 
\begin{align}
    \mathcal{S}^\In_\omega (r_*)
    \simeq \frac{\tilde{\sigma}(r_*)}{\pi} \, \Gamma_\omega\, \frac{2 \omega }{\kappa^2 + 4\omega^2} \theta (\omega - \sigma_{\rU\infty}) \,,
    \label{eqana72}
\end{align}
where $\Gamma_\omega$ is the greybody factor defined in Eq.~\eqref{eqGreybody}. 
For the other terms, we can use the results obtained in the Hartle--Hawking state.
Again, the terms proportional to $\kappa r_*$ arising from the integrals of $\mathcal{S}^{\text{(sub)}}_\omega$ and $\tanh(\pi \omega / \kappa)\, \mathcal{S}^{(0)}_\omega$ cancel each other, so that the condensate $\braket{\bar{\psi}\psi}$ remains finite in the limit $r_* \to -\infty$.
Equation \eqref{eqana71} can then be rewritten as 
\begin{align}
    \braket{\rU | \bar{\chi} \chi | \rU} (r_*) 
    &\simeq - \frac{\tilde{\sigma}(r_*)}{\pi} \bigg( \ln \frac{\mu}{2\kappa} + \gamma_\rE - \frac{1}{2} - \frac{\kappa \, \mathcal{R}_*}{s_\rh} + \mathcal{D}_\rU \bigg) \,,
    \label{eqana73}
\end{align}
where $\mathcal{R}_*$ is the constant appearing in Eqs.~\eqref{eqana35} and \eqref{eqana36}, and we have defined
\begin{align}
    \mathcal{D}_\rU \equiv \int_{\sigma_{\rU\infty}}^\infty d\omega \, \frac{2 \Gamma_\omega}{1 + e^{2\pi\omega/\kappa}} \frac{2\omega}{\kappa^2 + 4\omega^2} \,.
    \label{eqana74}
\end{align}
Substituting Eq.~\eqref{eqana73} into the right-hand side of Eq.~\eqref{eqchisce}, we obtain the self-consistent equation near the horizon. 
The horizon-limit mass $\sigma_\rh$ in the Unruh state is then given by
\begin{align}
    \frac{\sigma_\rh}{\sigma_{\rB\infty}} 
    &= \frac{\mathcal{R}_*}{\mathcal{F}(\sigma_{\rB \infty} M) +  4\,e^{-1/2} \, \sigma_{\rB \infty} M \mathcal{D}_\rU } \,. 
    \label{eqana75}
\end{align}
\begin{figure}[!t]
    \centering
    \includegraphics[width=\textwidth]{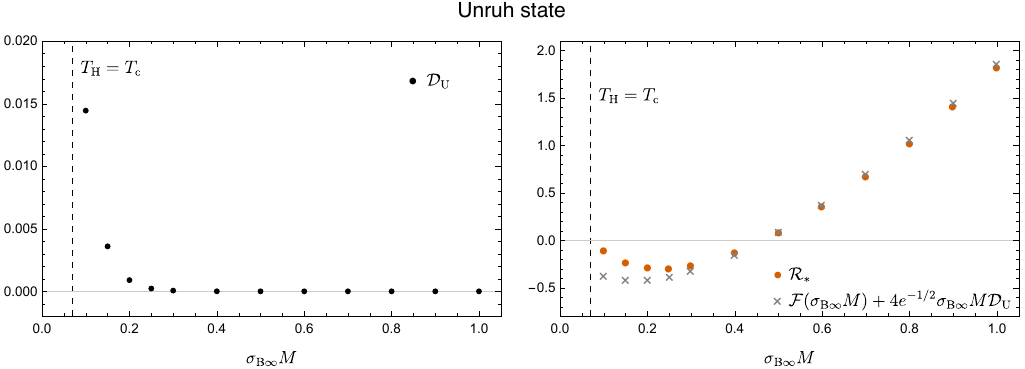}\\
    \includegraphics[width=0.5\textwidth]{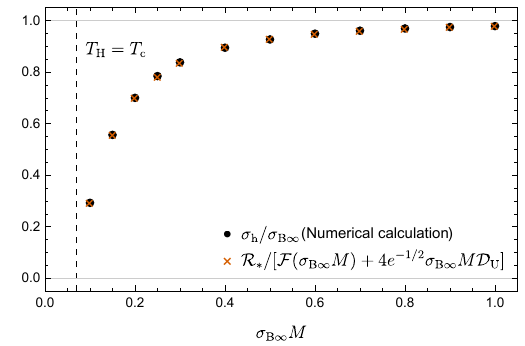}
    \vspace{-2pt}
    \caption{Consistency check of the numerical mass profiles in the Unruh state.
    Upper left: $\mathcal{D}_\rU$. 
    Upper right: $\mathcal{R}_*$ and $\mathcal{F}(\sigma_{\rB\infty} M) + 4\,e^{-1/2}\,\sigma_{\rB\infty} M\mathcal{D}_\rU$.
    Bottom: Comparison between $\sigma_\rh/\sigma_{\rB\infty}$ estimated from the mass profiles and $\mathcal{R}_*/[\mathcal{F}(\sigma_{\rB\infty} M) + 4\,e^{-1/2}\sigma_{\rB\infty} M\mathcal{D}_\rU]$.
    }
    \label{fig:plotCheckU}
\end{figure}
For the mass profiles obtained using the numerical procedure in Sec.~\ref{sec:profiles}, we calculate the greybody factor $\Gamma_\omega$ and evaluate $\mathcal{D}_\rU$ according to Eq.~\eqref{eqana74}.
Using the same mass profiles, we also determine $\mathcal{R}_*$ from Eq.~\eqref{eqana53}.
In Fig.~\ref{fig:plotCheckU}, we present $\mathcal{D}_\rU$ in the upper left panel and the numerator and denominator on the right-hand side of Eq.~\eqref{eqana75} in the upper right panel.
We compare both sides of Eq.~\eqref{eqana75} in the lower panel, with $\sigma_\rh$ estimated directly from the mass profiles.
This agreement provides a consistency check of the numerical solutions.

\subsection{Boulware state}
\label{subsec:AnalyticBoulware}

In the Boulware state, the condensate \eqref{eqcondregB} can be expressed near the horizon as
\begin{align}
    \braket{\rB | \bar{\chi} \chi | \rB} (r_*) 
    &\simeq - \int_0^\infty d\omega \, [
    \mathcal{S}^{(0)}_\omega (r_*) + \mathcal{S}^{(1)}_\omega (r_*) - \mathcal{S}^{\text{(sub)}}_\omega (r_*) ] \,.
    \label{eqana91}
\end{align}
For this state, we cannot use Eq.~\eqref{eqana11}, which assumes that the physical mass $\sigma(r_*)$ approaches a finite value $\sigma_\rh$ near the horizon.
Nevertheless, the large $\omega$ expansion of $\mathcal{S}^{(1)}_\omega(r_*)$ in Eq.~\eqref{eqana9-3} gives $\mathcal{S}^{(1)}_\omega(r_*) = \tilde{\sigma}(r_*)/(\pi\omega) + O(\omega^{-2})$ for a sufficiently smooth $\tilde{\sigma}(r_*)$, and hence
\begin{align}
    \int_0^{\Lambda} d\omega \,
    \mathcal{S}^{(1)}_\omega (r_*)
    = \frac{\tilde{\sigma}(r_*)}{\pi}
    \ln (\Lambda |r_*|)
    + \cdots \,,
    \label{eqana93}
\end{align}
where ``$\cdots$'' denotes terms that remain finite as $\Lambda \to \infty$ for fixed $r_*$.
The $\ln\Lambda$ term from the $\omega$-integral of $\mathcal{S}^{\text{(sub)}}_\omega(r_*)$ in Eq.~\eqref{eqana1} is thus canceled by that from $\mathcal{S}^{(1)}_\omega(r_*)$, as expected.
We assume that the omitted terms in Eq.~\eqref{eqana93} are at most of order $\tilde{\sigma}(r_*)\ln |r_*|$ as $r_* \to -\infty$, which is particularly appropriate when $\tilde{\sigma}(r_*)$ decays as a power law.
On the other hand, for the $\omega$-integral of $\mathcal{S}^{(0)}_\omega(r_*)$ given in Eq.~\eqref{eqana9-2}, we assume that the integration contour can be rotated to the positive imaginary axis for sufficiently negative $r_*$.
We then obtain
\begin{align}
    \int_0^\infty d\omega \, \mathcal{S}^{(0)}_\omega(r_*)
    &= \frac{1}{\pi} \text{Re} \bigg[\int_0^\infty d\omega \,
    B^\Up_\omega e^{-2i\omega r_*} \bigg]
    \notag \\
    &= \frac{1}{\pi} \text{Re} \bigg[ i \int_0^\infty dy \,
    B^\Up_{iy+0^+} e^{-2y |r_*|} \bigg]
    = \frac{1}{2\pi |r_*|} + o(|r_*|^{-1}) \,.
    \label{eqana94}
\end{align}
In the last equality, we have used $B^\Up_{\omega=0} = -i$, which follows from the solution of the Dirac equation \eqref{eqDirPos} at $\omega=0$: $\chi^{\Up +}_{\omega=0}(r_*) = i\,\chi^{\Up -}_{\omega=0}(r_*) \propto \exp \big[- \int_{-\infty}^{r_*} dr_*' \, \tilde{\sigma}(r_*') \big]$.

Using Eqs.~\eqref{eqana1}, \eqref{eqana93}, and \eqref{eqana94}, we express the condensate \eqref{eqana91} for large negative $r_*$ as
\begin{align}
    \braket{\rB | \bar{\chi} \chi | \rB} (r_*)
    \simeq -\frac{1}{2\pi |r_*|} + \frac{\tilde{\sigma}(r_*)}{\pi} \kappa |r_*| + \cdots \,,
    \label{eqana95}
\end{align}
where only the dominant contributions are explicitly shown.
For the self-consistent equation \eqref{eqchisce} to hold near the horizon, the two terms on the right-hand side of Eq.~\eqref{eqana95} must cancel each other.
This implies that the asymptotic behavior of the effective mass $\tilde{\sigma}(r_*)$ near the horizon is given by
\begin{align}
    \tilde{\sigma}(r_*) \simeq \frac{1}{2\kappa |r_*|^2} \simeq \frac{1}{2M [\ln f(r)]^2}\,,
    \label{eqana96}
\end{align}
which is consistent with the numerical results shown in the right panel of Fig.~\ref{fig:plotB}.
The corresponding physical mass $\sigma(r_*)$ then behaves as
\begin{align}
    \sigma(r_*)
    \simeq \frac{1}{2 M \sqrt{f(r)}\,[\ln f(r)]^2} \,,
    \label{eqana97}
\end{align}
which diverges toward the horizon $f(r) \to 0$.

\section{Conclusion}
\label{sec:conclusion}

In this paper, we have considered the Gross--Neveu model on a two-dimensional Schwarzschild background in the large $N$ limit and investigated the spontaneous breaking of the discrete chiral symmetry in different quantum states, namely, the Hartle--Hawking, Unruh, and Boulware states.
For each state, we evaluated the fermion condensate and studied the dynamically generated fermion mass using the self-consistent equation.
Our approach treats these states in a unified manner without assuming thermal equilibrium or relying on a gradient expansion.

At spatial infinity, the Hartle--Hawking and Boulware states reproduce the flat-space results for the fermion mass at the Hawking temperature and at zero temperature, respectively.
The asymptotic fermion mass in the Unruh state lies between these two values.
We have also found a qualitative difference between the Hartle--Hawking and Unruh states.
In the Hartle--Hawking state, the dynamically generated fermion mass vanishes continuously at a finite critical temperature.
In the Unruh state, however, the asymptotic self-consistent equation rules out such a continuous transition at any finite Hawking temperature.
This suggests that outgoing Hawking radiation alone is insufficient to restore the discrete chiral symmetry at spatial infinity.

For cases in which the fermion mass is nonzero at spatial infinity, we have then determined the radial mass profiles throughout the black hole exterior by solving the self-consistent equation numerically.
We have found that, in both the Hartle--Hawking and Unruh states, the fermion mass decreases toward the horizon.
Remarkably, in both states, the mass approaches a nonzero value at the horizon rather than vanishing.
This shows that the naive expectation based on the local Tolman temperature does not hold near the horizon.
In the Boulware state, on the other hand, the mass diverges toward the horizon, confirming the singular nature of this state at the horizon.

We have also analytically investigated the behavior of the mass in the horizon limit.
In both the Hartle--Hawking and Unruh states, two features are crucial: the cancellation of the divergent term proportional to $\kappa r_*$ in Eq.~\eqref{eqana1}, which arises from regularization, and the appearance of a finite contribution that determines the mass at the horizon.
Interestingly, both features arise from the residue at the leading Matsubara pole $\omega_* = i\kappa/2$, as shown in Eq.~\eqref{eqana39}.
The fact that the thermal weight $\tanh(\pi\omega/\kappa)$ and the up-mode reflection coefficient $B^{\Up}_\omega$ share a pole at $\omega_*$ is essential to this result.
As shown in Eqs.~\eqref{eqana52} and \eqref{eqana75}, the horizon value of the mass is proportional to the constant $\mathcal{R}_*$, which depends on  the mass profile throughout the black hole exterior.
In this sense, the mass at the horizon is not determined solely by local quantities near the horizon but encodes nonlocal information about the mass profile.

Although an extension to four-dimensional black hole spacetimes would be technically more involved, the framework developed here could be used to study state-dependent chiral symmetry breaking in models such as the Nambu--Jona-Lasinio model \cite{Nambu:1961tp}.
More broadly, it would be interesting to investigate how black holes affect symmetry breaking and restoration in different field theories and to explore the associated phenomenological implications, as in studies of chiral phase transitions catalyzed by primordial black holes \cite{Tanaka:2026geo} and electroweak symmetry restoration around magnetic black holes \cite{Maldacena:2020skw, Gervalle:2024yxj, Gervalle:2025awa}. 
We leave these issues for future work.

\section*{Acknowledgments}
K.N. thanks Masanori Tanaka and Takahiro Tanaka for helpful explanations of their related work.
K.N. was supported by JSPS KAKENHI Grant Numbers JP24KJ0117 and JP25K17389.
D.Y. was supported by JSPS KAKENHI Grant Number JP26K07084.
D.Y. also thanks OpenAI for providing free access to ChatGPT through the ChatGPT for Academic Researchers program.

\appendix

\section{Dirac equation in two dimensions}
\label{app:derivationDiraceq}

In this appendix, we show that the Dirac equation \eqref{eqDE1} in a general two-dimensional spacetime can be rewritten in the form \eqref{eqDE2}.
First, the zweibein ${e^A}_\mu$ and its inverse ${e_A}^\mu$ are defined to satisfy
\begin{align}
    &g_{\mu\nu} = {e^A}_\mu {e^B}_\nu \eta_{AB} \,,
    \qquad \eta_{AB} = {e_A}^\mu {e_B}^\nu g_{\mu\nu}\,,
    \qquad
    {e_A}^\mu {e^A}_\nu = \delta^\mu_\nu \,,
    \qquad 
    {e_A}^\mu {e^B}_\mu = \delta_A^B \,.
    \label{eqzweib}
\end{align}
The spin connection is defined by 
\begin{align}
    {{\omega_\mu}^A}_B = - {e_B}^\nu \partial_\mu {e^{A}}_\nu + {e^A}_\lambda {e_B}^\nu  \Gamma^\lambda_{\mu\nu} \,,
    \label{eqspinc}
\end{align}
where $\Gamma^\lambda_{\mu\nu} = (1/2) g^{\lambda \rho} (\partial_\mu g_{\rho \nu} + \partial_\nu g_{\mu \rho} - \partial_\rho g_{\mu \nu})$ is the Christoffel symbol.
We also use the following identity for gamma matrices in two dimensions,
\begin{align}
    \gamma^A [\gamma^B, \gamma^C] = 2 (\eta^{AB} \gamma^C - \eta^{AC} \gamma^B)\,.
    \label{eqgamma1}
\end{align}
This can be derived using $\{ \gamma^A, \gamma^B \} = 2\eta^{AB}$ and the fact that the totally antisymmetrized product of three gamma matrices vanishes identically in two dimensions.
Using Eq.~\eqref{eqgamma1} and $\omega_{\mu AB} = - \omega_{\mu BA}$, where $\omega_{\mu AB} \equiv \eta_{AC} {{\omega_{\mu}}^C}_B$, we can write the derivative part of the Dirac equation as 
\begin{align}
    i \slashed{\nabla} \psi 
    &= i \gamma^A {e_A}^\mu \bigg( \partial_\mu + \frac{1}{8} \omega_{\mu B C} [\gamma^B, \gamma^C] \bigg) \psi
    = i \gamma^A {e_A}^\mu \partial_\mu \psi + \frac{i}{2} {e_A}^\mu {{\omega_\mu}^A}_B \gamma^B \psi \,.
\end{align}
For the last term, we note that ${e_A}^\mu {{\omega_\mu}^A}_B = \partial_\mu {e_B}^\mu + \Gamma^\nu_{\nu\mu} {e_B}^\mu = (\sqrt{-g})^{-1} \partial_\mu ( \sqrt{-g} \, {e_B}^\mu)$, which follows from the definitions of the zweibein, spin connection, and Christoffel symbol.
We thus obtain
\begin{align}
    i \slashed{\nabla} \psi = i \gamma^A {e_A}^\mu \partial_\mu \psi + \frac{i}{2} \gamma^B \frac{1}{\sqrt{-g}} \partial_\mu ( \sqrt{-g} \, {e_B}^\mu) \psi \,,
\end{align}
which leads to Eq.~\eqref{eqDE2}.

\section{Normalization of mode functions}
\label{app:normalization}

In this appendix, we calculate the inner products of the mode functions $U^a_\omega(t,r_*)$ and $V^a_\omega(t,r_*)$ $(a=\In,\Up)$ given in Eq.~\eqref{eqdefUa} to determine the normalization constants $\mathcal{N}^a_\omega$.
For massless fields, a convenient way to calculate the inner product defined as in Eq.~\eqref{eqdefip} is to deform the Cauchy surface into a union of null surfaces, such as $H^- \cup \mathscr{I}^-$ or $H^+ \cup \mathscr{I}^+$. For example, the flux of the massless in modes vanishes on the past horizon $H^-$ and can be easily evaluated on past null infinity $\mathscr{I}^-$ \cite{Balakumar:2022zyx}. 
However, for massive fields, as in the present work, this approach seems to be less convenient because the in modes are associated with past timelike infinity $i^-$ rather than $\mathscr{I}^-$. We thus choose the spacelike Cauchy surface $t = \text{const.}$ and use Eq.~\eqref{eqip2} to calculate the inner products.
For the positive-frequency mode functions $U^a_\omega(t,r_*)$ ($a=\In, \Up$), the inner product is expressed as 
\begin{align}
    (U^a_\omega | U^{a'}_{\omega'}) 
    &= e^{i(\omega - \omega')t} \int_{-\infty}^\infty dr_* \, \chi^{a\dagger}_\omega (r_*) \, \chi^{a'}_{\omega'} (r_*) \,. 
    \label{eqipU1}
\end{align}
We note that the Dirac equation \eqref{eqDE3} gives
\begin{align}
    \omega \, \chi_\omega^a (r_*) &= - i \, \gamma^0 \gamma^1 \, \partial_{r_*} \chi_\omega^a (r_*) + \tilde{\sigma}(r_*) \, \gamma^0\, \chi_\omega^a (r_*) \,, 
    \label{eqipU2}\\
    \omega \, \chi_\omega^{a\dagger} (r_*) &= \partial_{r_*} \chi_\omega^{a\dagger}(r_*) \, i \,\gamma^0 \gamma^1 + \tilde{\sigma}(r_*) \, \chi^{a\dagger}_{\omega} (r_*) \, \gamma^0 \,.
    \label{eqipU3}
\end{align}
Thus, it follows that
\begin{align}
    (\omega - \omega') \int_{-\infty}^{\infty} dr_* \, \chi^{a \dagger}_\omega (r_*) \, \chi^{a'}_{\omega'} (r_*)
    &= \int_{-\infty}^{\infty} dr_* [ \partial_{r_*} \chi_\omega^{a\dagger}(r_*) \, i \,\gamma^0 \gamma^1 \, \chi^{a'}_{\omega'}(r_*) 
    - \chi^{a \dagger}_{\omega}(r_*) \, (- i \, \gamma^0 \gamma^1) \, \partial_{r_*} \chi^{a'}_{\omega'} (r_*)  
    ] 
    \notag \\
    &= \int_{-\infty}^{\infty} dr_* \, \partial_{r_*} [  \chi^{a \dagger}_{\omega}(r_*) \, i \, \gamma^0 \gamma^1 \, \chi^{a'}_{\omega'}(r_*)  ]
    \notag \\
    &= \big[\chi^{a \dagger}_{\omega}(r_*) \, i \, \gamma^0 \gamma^1 \, \chi^{a'}_{\omega'}(r_*) \big]_{r_* = - \infty}^{r_* = + \infty} \,,
    \label{eqipU4}
\end{align}
which implies that we should evaluate the ``boundary'' terms located at $r_* = \pm \infty$. 

Let us consider the case $a = a' = \In$ as a concrete example. 
Using the asymptotic form \eqref{eqchiin1} and $i \, \gamma^0 \gamma^1 = i\, \sigma_3$ in our gamma-matrix representation \eqref{eqgamma}, together with the identity $\lim_{L \to \infty}e^{\pm i (\omega -\omega') L} / (\omega - \omega') = \pm i \pi \delta (\omega - \omega')$, we obtain 
\begin{align}
    \lim_{L \to \infty} \frac{1}{\omega - \omega'} \big[\chi^{\In \dagger}_{\omega}(r_*) \, i \, \gamma^0 \gamma^1 \, \chi^{\In}_{\omega'}(r_*) \big]_{r_* = -L} 
    &= - |\mathcal{N}^\In_\omega|^2 |B^\In_\omega|^2 \pi \delta(\omega - \omega') \,,
    \label{eqipU5}\\
    \lim_{L \to \infty} \frac{1}{\omega - \omega'} \big[\chi^{\In \dagger}_{\omega}(r_*) \, i \, \gamma^0 \gamma^1 \, \chi^{\In}_{\omega'}(r_*) \big]_{r_* = L} 
    &= 
   |\mathcal{N}^\In_\omega|^2 \frac{2k}{\omega + k} (1 + |C^\In_\omega|^2) \pi \delta(\omega - \omega') 
   \label{eqipU6}\,.
\end{align}
Substituting these into Eq.~\eqref{eqipU4} yields 
\begin{align}
    \int_{-\infty}^{\infty} dr_* \, \chi^{\In \dagger}_\omega (r_*) \, \chi^{\In}_{\omega'} (r_*) 
    &= |\mathcal{N}^\In_\omega|^2 
    \bigg[ \frac{2k}{\omega + k} (1 + |C^\In_\omega|^2) + |B^\In_\omega|^2 \bigg] \pi \delta(\omega - \omega')
    \notag \\
    &=  |\mathcal{N}^\In_\omega|^2 \frac{4\pi k}{\omega + k} \delta(\omega - \omega') \,,
    \label{eqipU7}
\end{align}
where we have used the relation \eqref{eqWronsk1}.
Therefore, Eq.~\eqref{eqipU1} for $a = a' = \In$ becomes
\begin{align}
    (U^\In_\omega | U^{\In}_{\omega'})
    &= |\mathcal{N}^\In_\omega|^2 \frac{4\pi k}{\omega + k} \delta(\omega - \omega')  \,.
\end{align}
Comparing this with the normalization condition \eqref{eqortho1} yields $|\mathcal{N}^\In_\omega|^2 = (\omega + k) / (4\pi k)$. 
We can perform a similar calculation for $a = a' = \Up$ and  obtain $|\mathcal{N}^\Up_\omega|^2 = 1 / (2\pi)$. We can also verify that the in and up modes are orthogonal, $(U^\In_\omega|U^\Up_{\omega'}) = 0$.

Once the normalization of the positive-frequency mode functions $U^a_\omega(t,r_*)$ is fixed, that of the negative-frequency mode functions $V^a_\omega(t,r_*)$ is automatically determined, since our convention $\eta^a_{\omega}(r_*) = - i \sigma_3 \chi^{a*}_\omega (r_*)$ implies $(V^a_\omega | V^{a'}_{\omega'}) = (U^{a'}_{\omega'} | U^{a}_{\omega})$.
Moreover, the positive- and negative-frequency modes are orthogonal, $(U^a_\omega | V^{a'}_{\omega'}) = 0$.

\section{Kruskal modes and vacuum states}
\label{app:Kruskal}

\begin{figure}[!t]
    \centering
    \includegraphics[width=9cm]{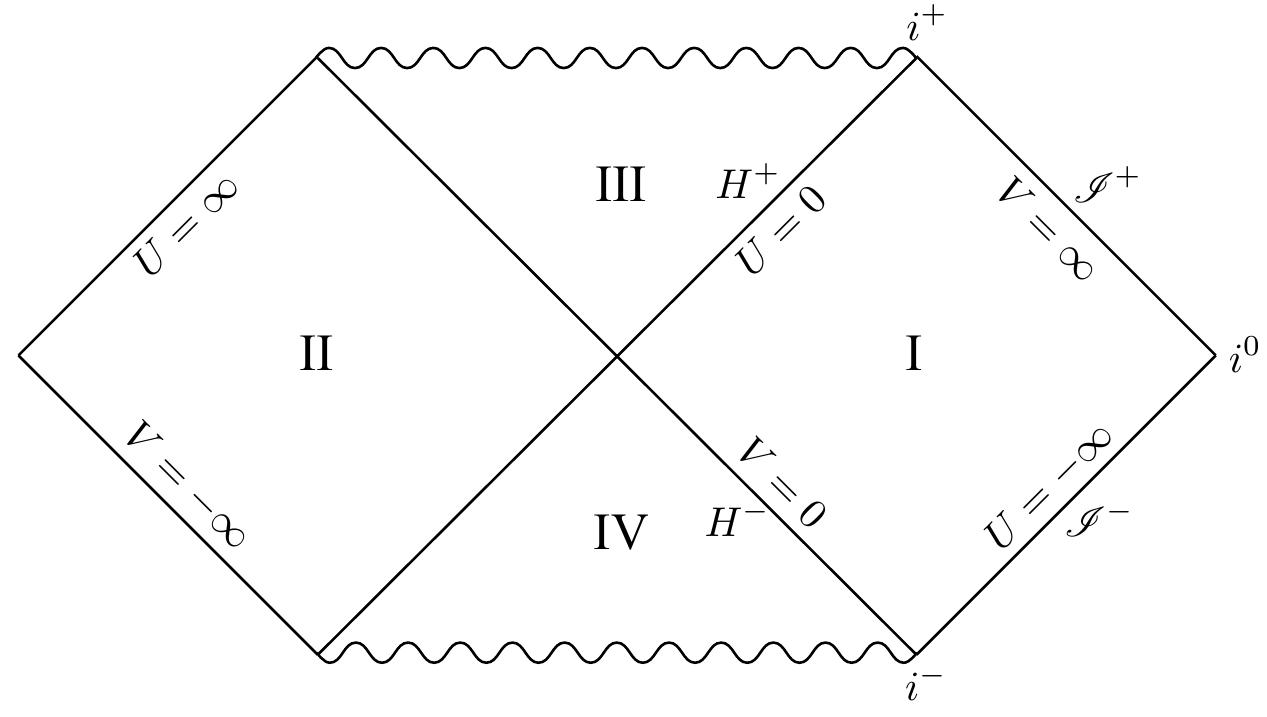}
    \vspace{-2pt}
    \caption{Conformal diagram of the maximally extended Schwarzschild spacetime.}
    \label{fig:conformal}
\end{figure}

In this appendix, we construct the mode functions with respect to the Kruskal coordinates, define the Unruh and Hartle--Hawking states, and derive the particle number distributions in each state.
The Kruskal coordinates $(U, V)$ are defined by
\begin{align}
    U = - \kappa^{-1} \, e^{-\kappa (t-r_*)} \,,
    \qquad 
    V = \kappa^{-1} \, e^{\kappa (t+r_*)} \,,
    \label{eqdefUV2}
\end{align}
with $\kappa = 1/(4M)$, so that the Schwarzschild metric \eqref{eqmet1} takes the form
\begin{align}
    ds^2 = \frac{C(r)}{2}( dU \, dV + dV \, dU ) \,,\qquad C(r) \equiv 
    \frac{1}{2\kappa r} e^{-2\kappa r} \,.
    \label{eqmetUV2}
\end{align}
The black hole exterior considered in the main text corresponds to region I ($U<0$, $V>0$) of the maximally extended spacetime, whose causal structure is illustrated in Fig.~\ref{fig:conformal}.
The extended spacetime contains another asymptotically flat region, denoted by region II ($U>0$, $V<0$).

In the main text, we used the zweibeins $e_0 = f^{-1/2}(r) \, \partial_t$ and $e_1 = f^{-1/2}(r) \, \partial_{r_*}$, which can be expressed in the Kruskal coordinates as
\begin{align}
    e_0 &= - \kappa f^{-1/2}(r) \, (U\, \partial_U - V\, \partial_V) \,,
    \qquad
    e_1 = \kappa f^{-1/2}(r) \, (U\, \partial_U + V\, \partial_V) \,.
    \label{eqzwei}
\end{align}
This frame is singular at both the past and future horizons.
Instead, we introduce the Kruskal frame, defined by the zweibeins
\begin{align}
    \hat{e}_0 = (2\kappa r)^{1/2} e^{\kappa r} (\partial_U + \partial_V) \,,
    \qquad
    \hat{e}_1 = - (2\kappa r)^{1/2} e^{\kappa r} (\partial_U - \partial_V) \,,
\end{align}
which is regular across both horizons.
The two frames are related by a local Lorentz transformation
$\hat{e}_A = {\Lambda_A}^B e_B$, with
\begin{align}
    {\Lambda_0}^0 = {\Lambda_1}^1 = \cosh(-\kappa t) \,,
    \qquad
    {\Lambda_0}^1 = {\Lambda_1}^0 = \sinh(-\kappa t) \,.
    \label{eqLorentz2}
\end{align}
In the main text, we defined the Dirac field $\psi$ in the frame \eqref{eqzwei} and used the rescaled field $\chi = f^{1/4}(r) \psi$.
From Eq.~\eqref{eqchihor}, we see that a mode with positive frequency $\omega$ behaves near the horizon as
\begin{align}
    \chi_\omega(x) =
    \begin{pmatrix}
        \chi^{+}_\omega(x) \\
        \chi^{-}_\omega(x)
    \end{pmatrix}
    \xrightarrow{r_* \to -\infty}
    \begin{pmatrix}
        A \, e^{-i\omega(t-r_*)} \\
        B \, e^{-i\omega(t+r_*)}
    \end{pmatrix}
    =
    \begin{pmatrix}
        A \, (-\kappa U)^{i\omega/\kappa} \\
        B \, (\kappa V)^{-i\omega/\kappa}
    \end{pmatrix}
\end{align}
with arbitrary coefficients $A$ and $B$.
In the Kruskal frame, the Dirac field is given by $\hat{\psi} = S(\Lambda) \psi$, where $S(\Lambda) = e^{-i \kappa t \hat{S}}$ is the spinor representation of the Lorentz transformation \eqref{eqLorentz2}, with the generator $\hat{S} = (i/4)[\gamma^0, \gamma^1] = (i/2)\sigma_3$.
For the rescaled field $\hat{\chi} \equiv C^{1/4}(r) \hat{\psi}$, the corresponding mode behaves near the horizon as
\begin{align}
    \hat{\chi}_\omega (x) = 
    \begin{pmatrix}
        \hat{\chi}^{+}_\omega (x)\\
        \hat{\chi}^{-}_\omega (x)
    \end{pmatrix}
    \xrightarrow{r_* \to - \infty}
    \begin{pmatrix}
        A \, (- \kappa U)^{-(1/2) + i\omega / \kappa} \\
        B \, (\kappa V)^{-(1/2) - i\omega /\kappa }
    \end{pmatrix} .
\end{align}

In the spinor $\hat{\chi} = (\hat{\chi}^{+}, \hat{\chi}^{-})^\rT$, the upper component $\hat{\chi}^{+}$ describes outgoing degrees of freedom crossing the past horizon of region I.
Since the upper components of the in-mode functions in Eq.~\eqref{eqexpchi} vanish on the horizon, the mode expansion of $\hat{\chi}^{+}$ on $V=0$, $U<0$ takes the form
\begin{align}
    \hat{\chi}^+(x) \big|_{V=0, U<0} &= \int_{0}^\infty d\omega \big[ b^\Up_\omega \,\hat{\chi}^{\text{(I)} \Up +}_\omega(x)
    + d^{\Up \dagger}_\omega \, \hat{\eta}^{\text{(I)}\Up +}_{\omega}(x)
    \big] \,,
    \label{expchiH-}
\end{align}
where $\hat{\chi}^{\text{(I)}\Up+}_\omega(x)$ is the positive-frequency up-mode function given on $V=0$ by
\begin{align}
    \hat{\chi}^{\text{(I)} \Up +}_\omega (x) \big|_{V=0} 
    &= \mathcal{N}^{\Up}_\omega (- \kappa U)^{-(1/2) + i\omega / \kappa} \theta(-U) \,,
\end{align}
and $\hat{\eta}^{\text{(I)}\Up+}_\omega(x) = -i \, \hat{\chi}^{\text{(I)}\Up+*}_\omega(x)$ is its negative-frequency counterpart.
The superscript ``(I)'' and the step function $\theta(-U)$ indicate that these are mode functions associated with region I, with support only on $U<0$.
To construct mode functions on the entire null surface $V=0$, we consider the corresponding region II modes given by
\begin{align}
    \hat{\eta}^{\text{(II)} \Down +}_\omega (x) \big|_{V=0} 
    &= \mathcal{N}^{\Up}_\omega (\kappa U)^{-(1/2) + i\omega / \kappa} \theta(U) \,,
\end{align}
and $\hat{\chi}^{\text{(II)}\Down+}_\omega(x) = -i \, \hat{\eta}^{\text{(II)}\Down+*}_\omega(x)$.
As Unruh \cite{Unruh:1976db} noted, positive-frequency modes with respect to $U$ are characterized by analyticity in the lower half of the complex $U$ plane.
Analytic continuation from $U<0$ to $U>0$ through the lower half-plane yields
\begin{align}
    (-U)^{-(1/2) \pm i\omega/\kappa}
    = -i \, e^{\mp \pi\omega/\kappa} \, U^{-(1/2) \pm i\omega/\kappa} \,.
\end{align}
The normalized positive-frequency Kruskal modes are thus given by
\begin{align}
    \cU^{\text{(R)}+}_\omega(x) = \alpha_\omega \, \hat{\chi}^{\text{(I)} \Up +}_\omega (x) - i \, \beta_\omega \, \hat{\eta}^{\text{(II)} \Down +}_\omega (x) \,, \\
    \cU^{\text{(L)}+}_\omega(x) = \beta_\omega \, \hat{\eta}^{\text{(I)} \Up +}_\omega (x) - i \, \alpha_\omega \, \hat{\chi}^{\text{(II)} \Down +}_\omega (x) \,,
\end{align}
where 
\begin{align}
    \alpha_\omega \equiv \frac{e^{\pi\omega / (2\kappa)}}{\sqrt{2\cosh(\pi \omega /\kappa)}}\,,
    \qquad 
    \beta_\omega \equiv \frac{e^{-\pi\omega / (2\kappa)}}{\sqrt{2\cosh(\pi \omega /\kappa)}} \,,
\end{align}
so that $\alpha_\omega^2 + \beta_\omega^2 = 1$.
The corresponding negative-frequency modes are obtained by charge conjugation as $\cV^{\text{(R)}+}_\omega(x) = -i \, \cU^{\text{(R)}+*}_\omega(x)$ and $\cV^{\text{(L)}+}_\omega(x) = -i \, \cU^{\text{(L)}+*}_\omega(x)$.
Introducing new annihilation operators $c^{\text{(R)}}_\omega$ and $c^{\text{(L)}}_\omega$ and creation operators $e^{\text{(R)}\dagger}_\omega$ and $e^{\text{(L)}\dagger}_\omega$, we expand the field on $V=0$ in terms of the Kruskal modes as
\begin{align}
    \hat{\chi}^+(x) \big|_{V=0} &= \int_{0}^\infty d\omega \big[ c^{\text{(R)}}_\omega \,\mathcal{U}^{\text{(R)} +}_\omega(x)
    + c^{\text{(L)}}_\omega \,\mathcal{U}^{\text{(L)} +}_\omega(x)
    + e^{\text{(R)} \dagger}_\omega \,\mathcal{V}^{\text{(R)} +}_\omega(x)
    + e^{\text{(L)} \dagger}_\omega \,\mathcal{V}^{\text{(L)} +}_\omega(x)
    \big] \,.
    \label{expchiH-full}
\end{align}
Comparing Eqs.~\eqref{expchiH-} and \eqref{expchiH-full}, we can express $b^\Up_\omega$ and $d^\Up_\omega$ as
\begin{align}
    b^\Up_\omega = \alpha_\omega \, c^{\text{(R)}}_\omega + \beta_\omega \, e^{\text{(L)}\dagger}_\omega \,, \qquad
    d^\Up_\omega = \alpha_\omega \, e^{\text{(R)}}_\omega + \beta_\omega \, c^{\text{(L)}\dagger}_\omega \,.
    \label{eqBog1}
\end{align}
The Unruh state is characterized as a vacuum state with respect to the Kruskal modes associated with the surface $V=0$:
\begin{align}
    c^{\text{(R)}}_\omega \ket{\rU}
    = c^{\text{(L)}}_\omega \ket{\rU}
    = e^{\text{(R)}}_\omega \ket{\rU}
    = e^{\text{(L)}}_\omega \ket{\rU}
    = 0\,.
    \label{eqappUdef}
\end{align}
From Eq.~\eqref{eqBog1}, the up-mode particle number distribution is then given by
\begin{align}
    \braket{\rU| b^{\Up \dagger}_\omega b^{\Up}_{\omega'} |\rU}
    = \braket{\rU| d^{\Up \dagger}_\omega d^{\Up}_{\omega'} |\rU}
    = \beta_\omega \beta_{\omega'} \delta(\omega-\omega') = \frac{1}{1 + e^{2\pi\omega/\kappa}} \delta(\omega-\omega') 
    = n_\omega \delta(\omega-\omega') 
    \,.
    \label{eqappUnum}
\end{align}
In addition, this state is defined to be annihilated by $b^\In_\omega$ and $d^\In_\omega$.
We thus obtain Eq.~\eqref{eqdefUvac}.

The Hartle--Hawking state is characterized as a vacuum state with respect to the Kruskal modes associated not only with $V=0$, as in the Unruh state, but also with $U=0$.
The degrees of freedom crossing $U=0$ are described by the lower spinor component $\hat{\chi}^{-}$.
On the future horizon of region I, both the transmitted in modes and the reflected up modes contribute to this component.
It is therefore convenient to introduce the down-mode annihilation operators as
\begin{align}
    b^\Down_\omega
    = B^\Up_\omega b^\Up_\omega
    + \frac{\mathcal{N}^\In_\omega}{\mathcal{N}^\Up_\omega}
    B^\In_\omega b^\In_\omega \,, \qquad
    d^\Down_\omega
    = B^\Up_\omega d^\Up_\omega
    + \frac{\mathcal{N}^\In_\omega}{\mathcal{N}^\Up_\omega}
    B^\In_\omega d^\In_\omega \,,
    \label{eqBog2}
\end{align}
where the in-mode contributions are absent for $\omega < \sigma_\infty$.
The mode expansion of $\hat{\chi}^-$ on $U=0$, $V>0$ then takes the form
\begin{align}
    \hat{\chi}^-(x) \big|_{U=0, V>0} &= \int_{0}^\infty d\omega \big[ b^\Down_\omega \,\hat{\chi}^{\text{(I)} \Down -}_\omega(x)
    + d^{\Down \dagger}_\omega \, \hat{\eta}^{\text{(I)}\Down -}_{\omega}(x)
    \big] \,,
    \label{expchiH+}
\end{align}
where $\hat{\chi}^{\text{(I)} \Down -}_\omega(x)$ and $\hat{\eta}^{\text{(I)}\Down -}_{\omega}(x)$ are the down-mode functions, which are purely ingoing at infinity for $\omega > \sigma_\infty$ and decay exponentially at infinity for $\omega < \sigma_\infty$.
The construction of Kruskal modes on the entire surface $U=0$ and the definition of the Hartle--Hawking state as the corresponding vacuum state proceed in the same way as for $V=0$.
As a result, we obtain the down-mode particle number distribution as
\begin{align}
    \braket{\rH | b^{\Down\dagger}_\omega b^\Down_{\omega'} | \rH}
    = \braket{\rH | d^{\Down\dagger}_\omega d^\Down_{\omega'} | \rH}
    = n_\omega \delta(\omega - \omega') \,.
\end{align}
Since the up modes also have the distribution $n_\omega$, Eqs.~\eqref{eqBog2}, \eqref{eqWronsk3-3}, and \eqref{eqnorm} imply that the in modes have the same distribution.
This completes the derivation of Eq.~\eqref{eqdefHvac}.

\section{Details of the numerical calculation}
\label{app:numerical}

In this appendix, we provide details of the numerical implementation.
We introduce the dimensionless variables $x \equiv r_*/M$, $\bar{\omega} \equiv \omega M$, and $m(x) \equiv \tilde{\sigma}(r_*) M$, so that the Dirac equation \eqref{eqDirPos} is rewritten as 
\begin{align}
   \frac{d}{dx}
   \begin{pmatrix}
       \chi^+_{\bar{\omega}} (x) \\
       \chi^-_{\bar{\omega}} (x)
   \end{pmatrix}
   = i
   \begin{pmatrix}
        \bar{\omega}    &- m(x) \\
        m(x) &- \bar{\omega}
   \end{pmatrix}
   \begin{pmatrix}
       \chi^+_{\bar{\omega}} (x) \\
       \chi^-_{\bar{\omega}} (x)
   \end{pmatrix}\,.
   \label{eqAppDir1}
\end{align}
For the computational domain $[x_{\min},x_{\max}]$, we set $x_{\min}=-35$ for the Hartle--Hawking and Unruh states and $x_{\min}=-201$ for the Boulware state, with $x_{\max}=200$ for all three states.
We first construct the unnormalized mode functions $\hat{\chi}^a_{\bar{\omega}}(x)$ ($a=\In,\Up$).
For the in modes, we impose the boundary conditions $\hat{\chi}^{\In +}_{\bar{\omega}}(x_{\min})=0$ and $\hat{\chi}^{\In -}_{\bar{\omega}}(x_{\min})=1$.
For the up modes, we impose $\hat{\chi}^{\Up +}_{\bar{\omega}}(x_{\max}) = 1$ and $\hat{\chi}^{\Up -}_{\bar{\omega}}(x_{\max}) = m_{\max}/(\bar{\omega}+\bar{k}_{\max})$ for $\bar{\omega} > m_{\max}$ or $\hat{\chi}^{\Up -}_{\bar{\omega}}(x_{\max}) = m_{\max}/(\bar{\omega} + i \bar{\rho}_{\max})$ for $\bar{\omega} < m_{\max}$, where $m_{\max} \equiv m(x_{\max})$, $\bar{k}_{\max}\equiv\sqrt{\bar{\omega}^2-m_{\max}^2}$, and $\bar{\rho}_{\max}\equiv\sqrt{m_{\max}^2-\bar{\omega}^2}$.
We divide the domain into small intervals of width $\Delta x=0.1$ and approximate $m(x)$ within each interval by a constant $\bar{m}=[m(x)+m(x\pm\Delta x)]/2$.
For $\bar{\omega}>\bar{m}$, the solution is then given by
\begin{align}
    \begin{pmatrix}
        \hat{\chi}^{a+}_{\bar{\omega}}(x\pm\Delta x)\\
        \hat{\chi}^{a-}_{\bar{\omega}}(x\pm\Delta x)
    \end{pmatrix}
    =
    \bigg[
        \cos(p\,\Delta x)
        \begin{pmatrix}
            1 & 0\\
            0 & 1
        \end{pmatrix}
        \pm\frac{i\sin(p\,\Delta x)}{p}
        \begin{pmatrix}
            \bar{\omega} & -\bar{m}\\
            \bar{m} & -\bar{\omega}
        \end{pmatrix}
    \bigg]
    \begin{pmatrix}
        \hat{\chi}^{a+}_{\bar{\omega}}(x)\\
        \hat{\chi}^{a-}_{\bar{\omega}}(x)
    \end{pmatrix},
\end{align}
where $p\equiv\sqrt{\bar{\omega}^2-\bar{m}^2}$.
For $\bar{\omega} \leq \bar{m}$, the solution is given by
\begin{align}
    \begin{pmatrix}
        \hat{\chi}^{a+}_{\bar{\omega}}(x\pm\Delta x)\\
        \hat{\chi}^{a-}_{\bar{\omega}}(x\pm\Delta x)
    \end{pmatrix}
    =
    \bigg[
        \cosh(\nu\,\Delta x)
        \begin{pmatrix}
            1 & 0\\
            0 & 1
        \end{pmatrix}
        \pm\frac{i\sinh(\nu\,\Delta x)}{\nu}
        \begin{pmatrix}
            \bar{\omega} & -\bar{m}\\
            \bar{m} & -\bar{\omega}
        \end{pmatrix}
    \bigg]
    \begin{pmatrix}
        \hat{\chi}^{a+}_{\bar{\omega}}(x)\\
        \hat{\chi}^{a-}_{\bar{\omega}}(x)
    \end{pmatrix},
\end{align}
where $\nu\equiv\sqrt{\bar{m}^2-\bar{\omega}^2}$.
For a given profile $m(x)$, we construct the mode functions over the entire domain by successively connecting the local solutions as described above.
To normalize the resulting mode functions, we read off the amplitude of the incoming wave for the in modes as $\hat{D}_\omega =
[ (\bar{\omega} + \bar{k}_{\max} ) \hat{\chi}^{\In -}_{\bar{\omega}}(x_{\max}) - m_{\max} \, \hat{\chi}^{\In +}_{\bar{\omega}} (x_{\max}) ] / (2\bar{k}_{\max})$ and that of the outgoing wave for the up modes as $\hat{A}_\omega = \hat{\chi}^{\Up +}_{\bar{\omega}}(x_{\min})$, up to overall phases.
The normalized mode functions are then given by
$\chi^{\In\pm}_{\bar{\omega}}(x) = \sqrt{(\bar{\omega}+\bar{k}_{\max})/(4\pi\bar{k}_{\max})} \, \hat{\chi}^{\In\pm}_{\bar{\omega}}(x)/|\hat{D}_\omega|$ and $\chi^{\Up\pm}_{\bar{\omega}}(x) = \hat{\chi}^{\Up\pm}_{\bar{\omega}}(x) / (\sqrt{2\pi}|\hat{A}_\omega|)$.
The greybody factor is also obtained as $\Gamma_\omega = 1-|\hat{\chi}^{\Up -}_{\bar{\omega}}(x_{\min}) / \hat{A}_\omega|^2$.

To evaluate the spectral integral in the self-consistent equation \eqref{eqSCEint}, we work with the dimensionless variables $\bar{\sigma}(x)\equiv\tilde{\sigma}(r_*)/\sigma_{\rB\infty}$ and $\Omega\equiv\omega/\sigma_{\rB\infty}$.
We also use $q\equiv\sqrt{\Omega^2-\bar{\sigma}_{\max}^2}$ for $\Omega>\bar{\sigma}_{\max}$ and an angular variable $\theta$ defined by $\Omega=\bar{\sigma}_{\max}\sin\theta$ for $\Omega<\bar{\sigma}_{\max}$, where $\bar{\sigma}_{\max}\equiv\bar{\sigma}(x_{\max})$.
The dimensionless form of the right-hand side of Eq.~\eqref{eqSCEint} is then evaluated as
\begin{align}
    \mathcal{I} [\bar{\sigma}] (x)
    &= 
    \int_0^{\pi/2} d\theta\,
    \bar{\sigma}_{\max} \cos\theta\,
    w^\Up_{\Omega} \mathcal{S}^\Up_{\Omega}(x)
    \notag\\
    &\quad + 
    \int_0^{q_{\max}}dq \,
    \frac{q}{\sqrt{q^2 + \bar{\sigma}_{\max}^2}}
    \big[ w^\In_\Omega \mathcal{S}^\In_{\Omega}(x) + w^\Up_\Omega \mathcal{S}^\Up_{\Omega}(x) \big]
    +\frac{\bar{\sigma}(x)}{\pi}
    \ln\bigg(
        \frac{\sqrt{f(r)}\,\bar{\mu}}{2\Omega_{\max}}
    \bigg) \,,
\end{align}
where $\bar{\mu}\equiv\mu/\sigma_{\rB\infty}$, $\Omega_{\max}\equiv\sqrt{q_{\max}^2+\bar{\sigma}_{\max}^2}$, $\mathcal{S}^a_\Omega(x) \equiv 2\,\text{Re}[\chi^{a+*}_{\bar{\omega}}(x) \, \chi^{a-}_{\bar{\omega}}(x)]$ with $\bar{\omega}=\sigma_{\rB\infty}M\Omega$, and $w^a_\Omega$ denotes the state-dependent weights.
The last term is obtained by approximating the spectral functions in the region $\Omega>\Omega_{\max}$ by their leading asymptotic form, $w^\In_\Omega \mathcal{S}^\In_\Omega (x) + w^\Up_\Omega \mathcal{S}^\Up_\Omega (x) \simeq \bar{\sigma}(x) / (\pi\Omega)$, and analytically combining their contribution with the subtraction term as
\begin{align}
    \lim_{\Lambda\to\infty}
    \frac{\bar{\sigma}(x)}{\pi}
    \bigg(
        \int_{\Omega_{\max}}^\Lambda \frac{d\Omega}{\Omega}
        - \int_0^\Lambda \frac{d\Omega}{\sqrt{\Omega^2 + f(r) \, \bar{\mu}^2}}
    \bigg)
    = \frac{\bar{\sigma}(x)}{\pi}
    \ln\bigg( \frac{\sqrt{f(r)} \, \bar{\mu}}{2\Omega_{\max}} \bigg) \,.
\end{align}
We set $q_{\max}=80$ and perform trapezoidal integration over $q$ and $\theta$ by dividing their integration ranges into $32000$ and $800$ intervals, respectively.
For a trial profile $\bar{\sigma}_i(x)$, we update the profile according to $\bar{\sigma}_{i+1}(x) = \eta\,\lambda \,\mathcal{I} [\bar{\sigma}_i] (x) + (1-\eta) \, \bar{\sigma}_i(x)$, where $\eta$ is a relaxation parameter and $\lambda$ is the coupling constant, which is set to unity by our choice of $\bar{\mu} = e^\pi$.
We choose the initial profile $\bar{\sigma}_0(x)=\sqrt{f(r)}$, corresponding to a uniform physical mass $\sigma(r_*) = \sigma_{\rB\infty}$. 
Here, $f(r)$ is expressed in terms of $x$ using the Lambert $W$ function as $f(r) = W(e^{x/2 - 1}) / [1 + W(e^{x/2 - 1})]$.
We set $\eta = 0.4$ for the Hartle--Hawking and Unruh states and $\eta = 0.1$ for the Boulware state due to the rapid variation of the mass near the horizon in the latter.
We repeat the iteration until the change in the normalized physical mass $\bar{\sigma}(x)/\sqrt{f(r)}$ between successive iterations is less than $10^{-4}$ at all grid points in $x$, using the absolute change where $\bar{\sigma}(x)/\sqrt{f(r)}$ is less than unity and the relative change elsewhere.

Finally, for the Hartle--Hawking and Unruh states, we estimate the horizon value of the obtained mass profile as $\sigma_\rh/\sigma_{\rB\infty} \simeq \bar{\sigma}(x)/\sqrt{f(r)}$ at $x = -20$.
To calculate the constant $\mathcal{R}_*$ following Eq.~\eqref{eqana53}, we solve for the ratio $z(x) \equiv - i\,\chi^{\Up -}_{\bar{\omega}_*}(x) / \chi^{\Up +}_{\bar{\omega}_*}(x)$ at $\bar{\omega}_* = i/8$ by successively connecting the local solutions with constant $\bar{m}$ within each interval of width $\Delta x$, starting from the boundary condition $z(x_{\max}) = - m_{\max} / (1/8 + \sqrt{1/64 + m_{\max}^2})$.
The constant $\mathcal{R}_*$ is then estimated as $\mathcal{R}_* \simeq e^{-x/4} z(x) - \sigma_\rh M e^{-1/2}x$ at $x=-20$.

\printbibliography
\end{document}